\documentclass[12pt]{article}
\usepackage{amsfonts}
\usepackage{bbm}
\usepackage{booktabs}
\usepackage{graphicx}
\graphicspath{{./}{figures/}}
\usepackage{placeins}
\usepackage{mathrsfs}
\usepackage{color}
\usepackage{soul}
\usepackage{verbatim}
\usepackage{cancel}
\usepackage{subfigure}
\usepackage{algpseudocode}
\usepackage{amsmath}
\usepackage[T1]{fontenc}
\usepackage{setspace}
\usepackage{geometry}             
\usepackage{amssymb}
\usepackage{amsmath}
\usepackage{epstopdf}
\usepackage{cases}
\usepackage{cite}

\usepackage[hyperindex=true,
pdfstartview=FitH,
bookmarksnumbered=true,
bookmarksopen=true,
citecolor=blue,
linkcolor=blue,
colorlinks=true,
urlcolor=black,
unicode]{hyperref}

\definecolor{rossoCP3}{cmyk}{0,.88,.77,.40}

\begin{document}
	
	\title{\bf Dissipation and Optimal Control of Black Hole Phase Transitions}
	\author{\small Chao Wang${}^{1}${}, Zhi Yuan Li${}^{2}${}, Xuan Rui Chen${}^{2}${}, Bin Wu${}^{2,3,4,5}$\thanks{{\em email}: \href{mailto:binwu@nwu.edu.cn}{binwu@nwu.edu.cn}}{ }
		\vspace{5pt}\\
		\small $^{1}${\it Institute of Physics, Shaanxi University of Technology, Hanzhong 723000, China}\\
		\small $^{2}${\it School of Physics, Northwest University, Xi'an 710127, China}\\
		\small $^{3}${\it Shaanxi Key Laboratory for Theoretical Physics Frontiers, Xi'an 710127, China}\\
		\small $^{4}${\it Peng Huanwu Center for Fundamental Theory, Xi'an 710127, China}\\
		\small $^{5}${\it Fundamental Discipline Research Center for Quantum Science and technology of }\\
		\small {\it Shaanxi Province, Xi’an 710127, China}
	}
	
	\date{}
	\maketitle
	
	\begin{spacing}{1.2}
		
		\begin{abstract}
			Reducing dissipation in finite-time evolution is a key issue in nonequilibrium thermodynamics. For Reissner--Nordstr\"om Anti-de Sitter (RN--AdS) black holes, studies of the van der Waals-like transition focus on barrier crossing, leaving open the question of how to minimize entropy production.	We address this by applying optimal transport theory to the overdamped Fokker--Planck dynamics of horizon radius fluctuations to determine the optimal evolution. Under a local Gaussian approximation, the required time-dependent pressure and electrostatic potential can be derived analytically. Varying these parameters guides the black hole from the metastable phase to the globally stable phase through the supercritical region. Furthermore, maintaining a positive Hawking temperature and pressure constrains the transition duration, excluding an instantaneous process. By establishing physical bounds on entropy production and transition speed, this work provides a systematic approach to optimizing nonequilibrium black hole phase transitions.
		\end{abstract}

		\section{Introduction}
		In thermodynamic processes, irreversible dissipation reduces the energy available for useful work \cite{Sekimoto:2010st,Seifert:2012st}. For any transition completed in a finite time, the total entropy produced depends on the path connecting the initial and final states. Finding the dynamical path that minimizes this entropy production is therefore a central problem in finite-time thermodynamics \cite{Schmiedl:2007,Gomez:2008ot}.

		This problem arises naturally in black hole thermodynamics, where treating the cosmological constant as pressure \cite{Kastor:2009wy,Dolan:2011xt} gives RN--AdS black holes a first-order transition between small black hole (SBH) and large black hole (LBH) phases, analogous to the liquid-gas phase transition of a van der Waals fluid \cite{Kubiznak:2012wp}. Of particular interest is the transition from a metastable phase to the globally stable phase, as in the freezing of supercooled water \cite{Wagner:2024cloud}. Traditional analyses based on the equilibrium free energy determine phase stability and coexistence, yet they characterize only static states and leave the transition timescale and dissipation undetermined. To capture this nonequilibrium process, recent studies model the horizon radius as a fluctuating variable evolving on a generalized free energy landscape at fixed external parameters \cite{Li:2020khm,Li:2021wcl,LiWang:2022gfl,Ali:2025landscape,Kumara:2023regular,Mann:2025chemistry}. Under these conditions, the transition proceeds through spontaneous relaxation, in which the black hole remains confined in the metastable well until a sufficiently large perturbation enables it to cross the barrier into the globally stable state. The barrier height delays escape \cite{LiuWang:2022instantons,Safir:2023massive}, landscape flattening accounts for critical slowing down \cite{Li:2025csd,Awal:2026critical,Awal:2026scrambling}, and entropy production quantifies the irreversible dissipation \cite{Wang:2026abc}. Alternatively, the same transition can be driven in finite time by varying external parameters, raising the question of which driving path minimizes the resulting dissipation.

		Finite-time optimal control addresses this question by systematically determining optimal driving protocols. This approach has been widely applied in microscopic and quantum systems, ranging from minimizing work in Brownian motion \cite{Schmiedl:2007,Gomez:2008ot} to optimizing the performance of quantum heat engines \cite{Cavina:2018optimal}. In gravitational physics, related optimization methods have been used to reduce dissipation in Penrose energy extraction \cite{Bravetti:2016penrose} and identify optimal paths for black hole evaporation and accretion \cite{Avramov:2025optimization}.
		
		Extending this framework to black hole phase transitions relies on time-dependent thermodynamic parameters, as in black hole heat engines where pressure and volume vary over a thermodynamic cycle \cite{Johnson:2014engines}, to dynamically reshape the generalized free energy landscape. This continuous deformation drives the horizon radius distribution \cite{Li:2021wcl,LiWang:2022gfl} and dictates the resulting entropy production \cite{Seifert:2012st}. Over a fixed duration, optimal transport theory both establishes a theoretical lower bound on this dissipation and specifies the dynamical evolution required to achieve it \cite{Aurell:2011ot,Aurell:2012ot,Nakazato:2021}. Within this framework, the present work minimizes the entropy production during a finite-time transition of an RN--AdS black hole from a metastable phase to a stable one. Matching this optimal evolution to the stochastic dynamics yields analytical protocols for the pressure and electrostatic potential that guide the transition through the supercritical region. At the end of the process, the pressure and charge return to their initial values, ensuring that the initial and final states are defined under the same external parameters. In addition, physical constraints further restrict the transition duration, preventing an instantaneous process.

		The remainder of this paper is organized as follows. Section~\ref{II} reviews the extended thermodynamics of RN--AdS black holes and the overdamped Fokker--Planck description of horizon radius fluctuations. Section~\ref{III} evaluates the entropy production during spontaneous transitions. Section~\ref{IV} establishes the finite-time lower bound on entropy production and derives the optimal control protocols. Section~\ref{V} concludes the paper. Throughout this work, we use Planck units with $G=c=\hbar=k_{\mathrm B}=1$.

		\section{RN--AdS Thermodynamics and Fluctuations}
		\label{II}
		
\begin{figure}[!htbp]
			\centering
			\includegraphics[width=0.70\textwidth]{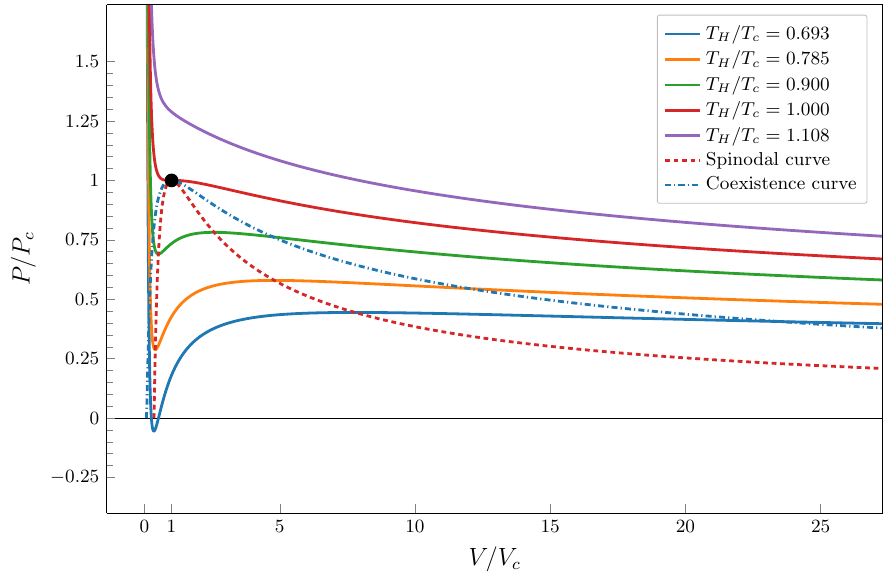}
			\caption{Reduced pressure $P/P_c$ versus reduced volume $V/V_c$ at fixed charge. The solid curves are labeled by the reduced Hawking temperature $T_H/T_c$. The blue dot-dashed coexistence curve and the red dashed spinodal curve meet at the critical point.}
			\label{fig:eos}
		\end{figure}

		In this section, we briefly review the extended thermodynamics of the RN--AdS black holes and the stochastic dynamics governing horizon radius fluctuations. Consider a four-dimensional RN--AdS black hole described by the Einstein--Maxwell action\cite{Chamblin:1999charged}
		\begin{equation}
			I = \frac{1}{16\pi }\int d^4x\sqrt{-g}\left(R+\frac{6}{l^2}-F_{\mu\nu}F^{\mu\nu}\right),
		\end{equation}
		where $R$ is the Ricci scalar, $l$ the AdS radius, and $F_{\mu\nu}=\partial_\mu A_\nu-\partial_\nu A_\mu$. The RN--AdS metric is
		\begin{equation}
			ds^2 = -f(r)dt^2 + f(r)^{-1}dr^2 + r^2 d\Omega^2,
		\end{equation}
		with
		\begin{equation}
			f(r) = 1 - \frac{2M}{r} + \frac{Q^2}{r^2} + \frac{r^2}{l^2}, \quad \Phi(r) = \frac{Q}{r}.
		\end{equation}
		Here $M$ is the mass, $Q$ the charge, and $\Phi$ the electrostatic potential relative to infinity. In extended thermodynamics, $P=-\Lambda/(8\pi)=3/(8\pi l^2)$ is the pressure associated with the cosmological constant \cite{Kastor:2009wy,Dolan:2011xt}. At the outer horizon $r_h$, the condition $f(r_h)=0$ gives\cite{Kubiznak:2012wp}
		\begin{equation}
			M(r_h, P, Q) = \frac{r_h}{2}\left(1 + \frac{8}{3}\pi P r_h^2 + \frac{Q^2}{r_h^2}\right).
		\end{equation}
		The associated thermodynamic quantities are given by \cite{Kastor:2009wy,Kubiznak:2012wp}
		\begin{equation}
			S = \pi r_h^2, \qquad
			V = \left(\frac{\partial M}{\partial P}\right)_{S,Q} = \frac{4}{3}\pi r_h^3, \qquad
			T_H = \frac{f'(r_h)}{4\pi},
		\end{equation}
		where $S$ is the Bekenstein--Hawking entropy, $V$ is the thermodynamic volume conjugate to $P$, and $T_H$ is the Hawking temperature. Combining these relations establishes the equation of state
		\begin{equation}
			P = \frac{T_H}{2r_h} - \frac{1}{8\pi r_h^2} + \frac{Q^2}{8\pi r_h^4}.
		\end{equation}
				At fixed $Q$, the critical isotherm has a horizontal inflection point, where $(\partial P/\partial V)_{T_H,Q}=(\partial^2 P/\partial V^2)_{T_H,Q}=0$. Applying these conditions to the equation of state gives \cite{Kubiznak:2012wp}
		\begin{equation}
			T_c=\frac{1}{3\sqrt{6}\,\pi |Q|},\qquad
				P_c=\frac{1}{96\pi Q^2},\qquad
			V_c=8\pi\sqrt{6}\,|Q|^3.
		\end{equation}
		The isotherms in Fig.~\ref{fig:eos} are plotted in units of these critical values.
		For subcritical temperatures ($T_H<T_c$), the isotherms exhibit a characteristic oscillation with two turning points. These points separate the stable SBH branch at small volumes from the LBH branch at large volumes. The intermediate region, where pressure anomalously increases with volume, represents a thermodynamically unstable state. The limits of local stability for these phases are traced by the red dashed spinodal curve. Meanwhile, the actual phase transition is governed by the blue dot-dashed coexistence curve, which identifies the SBH and LBH states that share identical Gibbs free energies \cite{Li:2025csd}. 
		
		These two boundaries converge at the critical point ($V/V_c=P/P_c=1$), marking the termination of the first-order phase transition. At supercritical temperatures ($T_H>T_c$), the isotherms decrease monotonically, and the distinction between the SBH and LBH phases vanishes.

\begin{figure}[!htbp]
			\centering
			\includegraphics[width=0.70\textwidth]{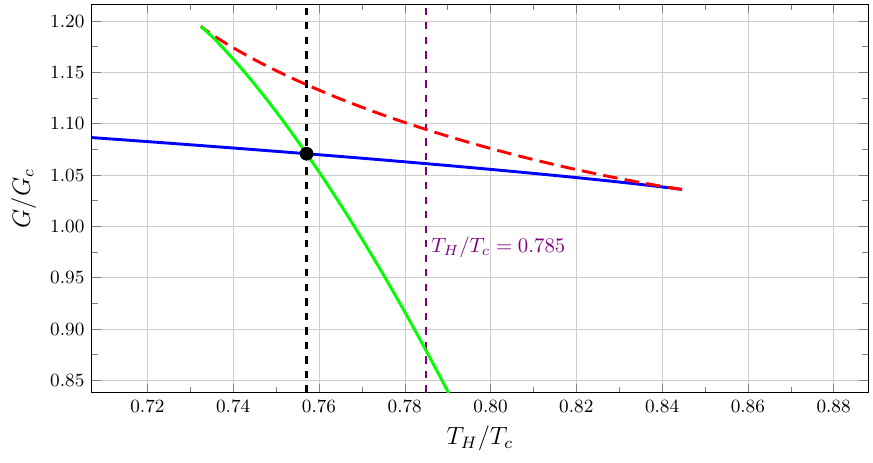}
			\caption{Reduced Gibbs free energy $G/G_c$ versus reduced Hawking temperature $T_H/T_c$ at $P/P_c=1/2$. The black dot marks SBH--LBH coexistence phase \cite{Wang:2026abc}.}
			\label{fig:swallowtail}
		\end{figure}

		At fixed pressure and charge, the phase with the lowest Gibbs free energy $G=M-T_HS$ is thermodynamically favored at a given temperature. Expressed in units of its critical value $G_c=\sqrt{6}\,|Q|/3$, the Gibbs free energy exhibits a swallowtail structure as a function of the reduced Hawking temperature at $P=P_c/2$, as shown in Fig.~\ref{fig:swallowtail}.
		Within this structure, the blue and green solid curves trace the SBH and LBH branches, respectively, bridged by the red dashed curve representing the unstable intermediate state. The blue and green branches intersect at the black dot, defining the phase coexistence temperature marked by the black vertical dashed line. Above this temperature, the LBH branch attains the lowest free energy and becomes globally stable, rendering the SBH branch metastable. For the transition studied below, the temperature is fixed at $T=0.785\,T_c$, as indicated by the purple vertical dashed line intersecting the three branches.

\begin{figure}[!htbp]
			\centering
			\includegraphics[width=0.6\textwidth]{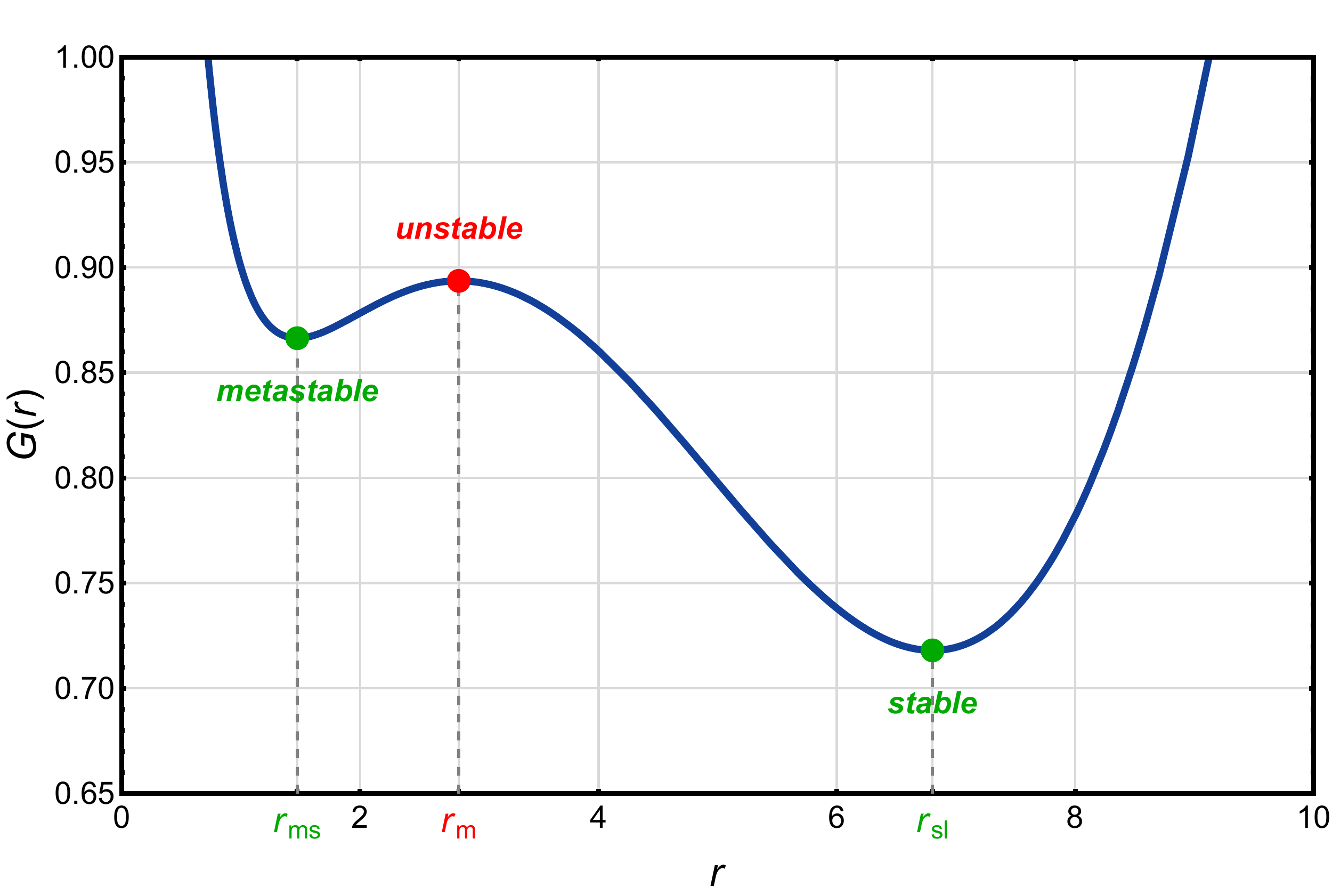} 
			\caption{The generalized free energy landscape $\mathcal{G}(r)$ at fixed $P$ and bath temperature $T = 0.785\,T_c$. The local minima occur at the metastable SBH radius $r_{\mathrm{ms}}$ and the stable LBH radius $r_{\mathrm{sl}}$, separated by an unstable maximum at $r_{\mathrm{m}}$ \cite{Wang:2026abc}.}
			\label{fig:landscape}
		\end{figure}

		Building on established stochastic frameworks, the transition between these equilibrium states is modeled by treating the horizon radius $r$ as a fluctuating macroscopic variable coupled to a thermal bath at the fixed temperature $T$. Under this formulation, the corresponding generalized free energy \cite{Li:2021wcl,LiWang:2022gfl,Wang:2026abc} is
		\begin{equation}
			\mathcal{G}(r; T, P, Q) = M(r, P, Q) - T S(r) = \frac{r}{2}\left(1 + \frac{8}{3}\pi P r^2 + \frac{Q^2}{r^2}\right) - \pi T r^2.\label{eq:free_energy}
		\end{equation}
		At fixed $P$ and $Q$, its derivative is 
		$$\partial_r\mathcal{G}=2\pi r[T_H(r)-T].$$ 
		The slope therefore reflects the temperature difference between the black hole and the heat bath, vanishing at the stationary points where $T_H=T$. The resulting generalized free energy landscape at $T = 0.785\,T_c$, adapted from Ref.~\cite{Wang:2026abc}, is shown in Fig.~\ref{fig:landscape}.
		Its three stationary points correspond directly to the three branches intersected by the purple line in Fig.~\ref{fig:swallowtail}. Specifically, the metastable SBH minimum at $r_{\mathrm{ms}}$ and the globally stable LBH minimum at $r_{\mathrm{sl}}$ are separated by an unstable barrier maximum at $r_{\mathrm{m}}$.

		Driven by a sufficiently large thermal fluctuation, the black hole can overcome the free energy barrier and transition from the metastable SBH state to the stable LBH state. This spontaneous transition is described by the horizon radius probability density $\rho(r,t)$, where $t$ parametrizes the thermodynamic relaxation of the black hole in contact with the heat bath \cite{Wang:2026abc}. We consider evolution on timescales much longer than the inertial relaxation time of the horizon radius, so inertia can be neglected \cite{Li:2021wcl,Wang:2026abc}. In this overdamped regime, the dynamics are modeled with a constant mobility $\mu$, which acts as the inverse friction of the system. To ensure that the black hole ultimately reaches thermal equilibrium with the bath, the diffusion coefficient $D$ is fixed by the Einstein relation $D=\mu T$, linking the thermal fluctuations directly to this friction \cite{Seifert:2012st}. Governed by these physical conditions, the probability density obeys the overdamped Fokker--Planck equation \cite{Risken:1989}
		\begin{equation}
			\partial_t\rho=\partial_r\!\left(\mu\,\partial_r\mathcal{G}\,\rho\right)+D\,\partial_r^2\rho,
			\label{eq:fokker_planck}
		\end{equation}
		where $\rho(r,t)$ is normalized over the physical domain $r>0$, with $\rho(r,0)$ denoting the initial distribution. The associated probability current is
		\begin{equation}
			\mathcal{J}=-\mu(\partial_r\mathcal{G})\rho-D\partial_r\rho.
			\label{eq:prob_current}
		\end{equation}
		The time evolution of the probability density is thus governed by the continuity equation
		\begin{equation}
			\partial_t\rho+\partial_r\mathcal{J}=0,
			\label{eq:continuity}
		\end{equation}
		which enforces the local conservation of probability.

		\section{Entropy Production during Spontaneous Transitions}
		\label{III}
		During a spontaneous transition, the black hole exchanges heat with a thermal bath at a fixed temperature while its pressure and charge remain constant, making the generalized free energy in Eq.~\eqref{eq:free_energy} time independent. Asymptotically, the system relaxes to thermal equilibrium. Since the equilibrium probability density is stationary ($\partial_t\rho_{\mathrm{eq}}(r)=0$), the continuity equation in Eq.~\eqref{eq:continuity} implies $\partial_r\mathcal{J}=0$, meaning that the probability current is spatially uniform. Combined with the vanishing probability current at the boundaries $r=0$ and $r\to\infty$, this requires the current to be zero everywhere. Setting this current to zero in Eq.~\eqref{eq:prob_current} and applying the Einstein relation yields the equilibrium Boltzmann distribution \cite{Li:2021wcl}
		\begin{equation}
			\rho_{\mathrm{eq}}(r)
			=\frac{1}{\mathcal{Z}}e^{-\mathcal{G}(r)/T},
			\qquad
			\mathcal{Z}=\int_0^\infty e^{-\mathcal{G}(r)/T}\,dr,
			\label{eq:boltzmann_eq}
		\end{equation}
		where $\mathcal{Z}$ is the normalization constant, which can be regarded as a partition function. Taking the natural logarithm of Eq.~\eqref{eq:boltzmann_eq} and differentiating with respect to $r$ gives
		\begin{align}
			\ln\rho_{\mathrm{eq}}(r) &= -\frac{\mathcal{G}(r)}{T} - \ln\mathcal{Z},\quad \partial_r\mathcal{G}(r) = -T\,\partial_r\ln\rho_{\mathrm{eq}}(r) \label{eq:ln_boltzmann}
		\end{align}
		where the constant $\ln\mathcal{Z}$ vanishes upon differentiation. Substituting this gradient together with the Einstein relation into Eq.~\eqref{eq:prob_current} recasts the nonequilibrium probability current in terms of the density ratio
		\begin{equation}
			\mathcal{J}(r,t) = -\mu T\rho(r,t)\,\partial_r\ln\frac{\rho(r,t)}{\rho_{\mathrm{eq}}(r)}.
			\label{eq:prob_current_ratio}
		\end{equation}
		Any nonzero probability current generates irreversible dissipation. In overdamped stochastic thermodynamics, the associated entropy production rate is defined as \cite{Seifert:2012st,Wang:2026abc}
		\begin{equation}
			\Pi(t) = \frac{1}{\mu T}\int_0^\infty\frac{\mathcal{J}(r,t)^2}{\rho(r,t)}\,dr,
			\label{eq:epr_def}
		\end{equation}
		which satisfies $\Pi(t)\ge 0$ and vanishes if and only if $\mathcal{J}(r,t)=0$ everywhere. Integrating $\Pi(t)$ over a duration $\tau$ gives the total entropy production $\Sigma(\tau)=\int_0^\tau\Pi(t)\,dt$.

		The statistical uncertainty inherent in this fluctuating horizon radius can be quantified by the Shannon information entropy \cite{Wang:2026abc,Seifert:2012st}
		\begin{equation}
			S_{\mathrm{info}}(t)=-\int_0^\infty\rho(r,t)\ln\rho(r,t)\,dr.
			\label{eq:information_entropy}
		\end{equation}
		Beyond this measure of uncertainty, the relative deviation of the instantaneous distribution $\rho(r,t)$ from the equilibrium density $\rho_{\mathrm{eq}}(r)$ is evaluated by the Kullback--Leibler (KL) divergence. Its nonnegativity follows by applying $-\ln x\geq 1-x$ to the ratio $x=\rho_{\mathrm{eq}}(r)/\rho(r,t)$ wherever both densities are positive \cite{Kullback:1951}
		\begin{align}
			D_{\mathrm{KL}}(\rho(r,t)\Vert\rho_{\mathrm{eq}}(r))
			&= \int_0^\infty\rho(r,t)\ln\frac{\rho(r,t)}{\rho_{\mathrm{eq}}(r)}\,dr \label{eq:kl_definition}\\
			&\ge \int_0^\infty\rho(r,t)\left( 1 - \frac{\rho_{\mathrm{eq}}(r)}{\rho(r,t)} \right) dr \nonumber\\
			&= \int_0^\infty \rho(r,t)\,dr - \int_0^\infty \rho_{\mathrm{eq}}(r)\,dr= 0.\nonumber
		\end{align}
		Since the integral runs over all $r>0$, the KL divergence depends only on time $t$. It vanishes if and only if $\rho(r,t)=\rho_{\mathrm{eq}}(r)$, indicating that the system has relaxed to thermal equilibrium. Substituting Eq.~\eqref{eq:ln_boltzmann} together with the information entropy in Eq.~\eqref{eq:information_entropy} into Eq.~\eqref{eq:kl_definition} yields
		\begin{equation}
			D_{\mathrm{KL}}(\rho(r,t)\Vert\rho_{\mathrm{eq}}(r))
			=-S_{\mathrm{info}}(t)+\frac{\langle\mathcal{G}\rangle_t}{T}+\ln\mathcal{Z},
			\label{eq:kl_information}
		\end{equation}
		where $\langle A\rangle_t=\int_0^\infty\rho(r,t)A(r)\,dr$ denotes the expectation value of a physical quantity $A(r)$. Differentiating the KL divergence in Eq.~\eqref{eq:kl_definition} with respect to time gives \cite{Ito:2024geometry}
		\begin{align*}
			\frac{d}{dt}D_{\mathrm{KL}}(\rho(r,t)\Vert\rho_{\mathrm{eq}}(r))
			&=\int_0^\infty\left[(\partial_t\rho(r,t))\ln\frac{\rho(r,t)}{\rho_{\mathrm{eq}}(r)}
			+\rho(r,t)\,\partial_t\ln\frac{\rho(r,t)}{\rho_{\mathrm{eq}}(r)}\right]dr \\
			&=\int_0^\infty(\partial_t\rho(r,t))\ln\frac{\rho(r,t)}{\rho_{\mathrm{eq}}(r)}\,dr
			+\int_0^\infty\partial_t\rho(r,t)\,dr \\
			&=-\int_0^\infty(\partial_r\mathcal{J})\ln\frac{\rho(r,t)}{\rho_{\mathrm{eq}}(r)}\,dr,
		\end{align*}
		where the second line uses the time independence of $\rho_{\mathrm{eq}}(r)$, and the third line follows from probability conservation together with the continuity equation in Eq.~\eqref{eq:continuity}. Performing integration by parts with vanishing boundary terms and substituting Eqs.~\eqref{eq:prob_current_ratio} and \eqref{eq:epr_def} then gives \cite{Ge:2010,Ito:2024geometry}
		\begin{align}
			\frac{d}{dt}D_{\mathrm{KL}}(\rho(r,t)\Vert\rho_{\mathrm{eq}}(r))
			&=\int_0^\infty\mathcal{J}\,\partial_r\ln\frac{\rho(r,t)}{\rho_{\mathrm{eq}}(r)}\,dr \nonumber\\
			&=-\frac{1}{\mu T}\int_0^\infty\frac{\mathcal{J}^2}{\rho(r,t)}\,dr
			=-\Pi(t).
			\label{eq:kl_epr}
		\end{align}
		Substituting the thermodynamic relation $\mathcal{G}=M-TS$ into the time derivative of Eq.~\eqref{eq:kl_information} directly decomposes the entropy production rate into three distinct physical contributions
		 \begin{equation}
		 	\Pi(t)=\frac{dS_{\mathrm{info}}}{dt}
		 	+\frac{d\langle S\rangle_t}{dt}
		 	-\frac{1}{T}\frac{d\langle M\rangle_t}{dt}.
		 	\label{eq:physical_entropy_contributions}
		 \end{equation}
		 The first two terms capture the entropy change rate of the black hole. At fixed pressure and charge, $-\frac{d\langle M\rangle_t}{dt}$ equals the net heat flux from the black hole into the thermal bath, identifying the final term as the associated entropy flux into the bath \cite{Kubiznak:2012wp,Seifert:2012st}. Consequently, $\Pi(t)$ represents the total entropy production rate of the black hole and the thermal bath.
		 
		For the initial density $\rho(r,0)$, integrating Eq.~\eqref{eq:kl_epr} up to time $t$ yields
		\begin{equation}
			\Sigma(t)
			=D_{\mathrm{KL}}(\rho(r,0)\Vert\rho_{\mathrm{eq}}(r))
			-D_{\mathrm{KL}}(\rho(r,t)\Vert\rho_{\mathrm{eq}}(r)).
			\label{eq:finite_relaxation_cost}
		\end{equation}
		The second term measures the remaining departure from equilibrium. After complete relaxation, the system reaches the equilibrium distribution, yielding a total entropy production of $\Sigma(\infty)=D_{\mathrm{KL}}(\rho(r,0)\Vert\rho_{\mathrm{eq}}(r))$. In general, entropy production is determined by the dynamical process rather than the endpoint states themselves. At fixed thermodynamic parameters, however, Eq.~\eqref{eq:kl_epr} expresses the entropy production rate as the decrease of the KL divergence relative to a time-independent equilibrium distribution, so the resulting time integral depends only on the initial distribution and the distribution reached at the end of relaxation \cite{Seifert:2012st,Ito:2024geometry}.

		To estimate the total entropy produced during this spontaneous transition at fixed thermodynamic parameters, the initial metastable SBH state is assumed to reach local thermal equilibrium near $r_{\mathrm{ms}}$ before appreciable escape across the barrier occurs \cite{Li:2021wcl}, so that the initial density is given by a Boltzmann distribution restricted to the SBH well. Expanding the generalized free energy to second order around the minima in Fig.~\ref{fig:landscape} yields
		\begin{equation}
			\mathcal{G}^{(2)}_i(r)=\mathcal{G}(r_i)
			+\frac{\mathcal{G}''(r_i)}{2}(r-r_i)^2,
			\qquad i=\mathrm{ms},\mathrm{sl}.
			\label{eq:gaussian_free_energy}
		\end{equation}
		The linear term vanishes since $\mathcal{G}'(r_i)=0$ at each minimum. Substituting Eq.~\eqref{eq:gaussian_free_energy} into the Boltzmann factor gives Gaussian profiles with variances $\sigma_i^2=T/\mathcal{G}''(r_i)$ \cite{Wang:2026abc}. 
		With the initial state localized near $r_{\mathrm{ms}}$ and the equilibrium probability concentrated near the deeper minimum $r_{\mathrm{sl}}$, the normalized initial and equilibrium densities take the forms
		\begin{equation}
			\rho(r,0)\simeq\frac{1}{\sqrt{2\pi}\sigma_{\mathrm{ms}}}
			\exp\!\left[-\frac{(r-r_{\mathrm{ms}})^2}{2\sigma_{\mathrm{ms}}^2}\right],
			\qquad
			\rho_{\mathrm{eq}}(r)\simeq\frac{1}{\sqrt{2\pi}\sigma_{\mathrm{sl}}}
			\exp\!\left[-\frac{(r-r_{\mathrm{sl}})^2}{2\sigma_{\mathrm{sl}}^2}\right],
			\label{eq:endpoint_gaussians}
		\end{equation}
		where $r_i\gg\sigma_i$ makes the tails at nonpositive radii negligible and allows extending the normalization integrals to the full real line. The initial information entropy and mean free energy in Eq.~\eqref{eq:kl_information} are evaluated in the metastable SBH well, while the equilibrium partition function is approximated by the Gaussian integral over the LBH well. The resulting estimate for the total entropy production is
		\begin{equation}
			\Sigma(\infty)\simeq
			\frac{\Delta\mathcal{G}}{T}
			+\frac{1}{2}\ln\frac{\sigma_{\mathrm{sl}}^2}{\sigma_{\mathrm{ms}}^2}
			=\frac{\Delta\mathcal{G}}{T}
			+\frac{1}{2}\ln\frac{\mathcal{G}''(r_{\mathrm{ms}})}{\mathcal{G}''(r_{\mathrm{sl}})}.
			\label{eq:total_sigma}
		\end{equation}
		Here, $\Delta\mathcal{G}=\mathcal{G}(r_{\mathrm{ms}})-\mathcal{G}(r_{\mathrm{sl}})$ is the free energy difference between the local minima. This formula demonstrates that the total dissipation is determined by this free energy drop and the change in thermal fluctuation widths, independent of the barrier height separating the two phases.

		\section{Finite-Time Optimal Control}
		\label{IV}
		
		\subsection{Minimum Entropy Production}
		\label{sec:minimum_entropy}

\begin{figure}[!htbp]
			\centering
			\subfigure[]{
				\includegraphics[width=0.4\textwidth]{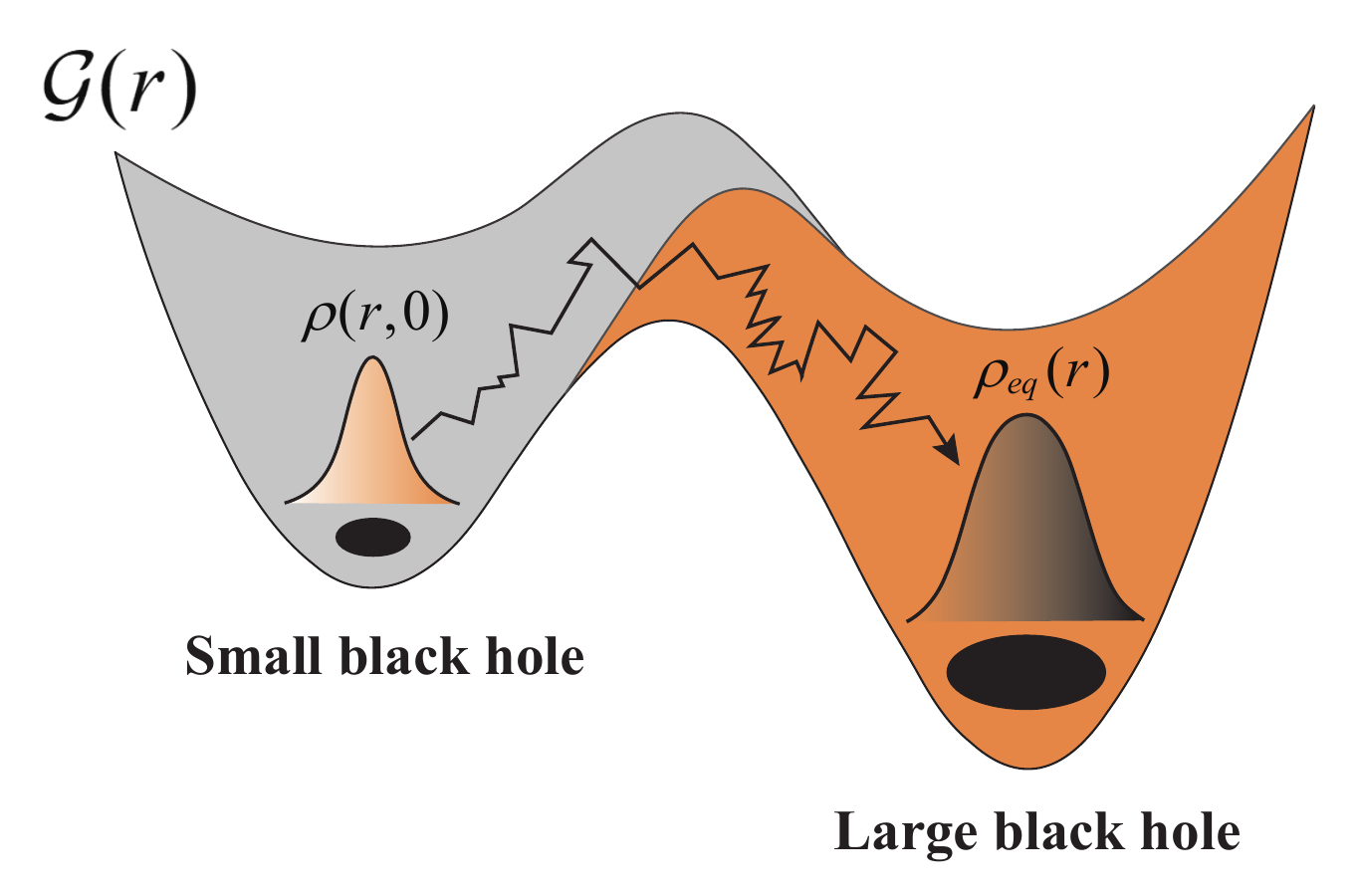}
				\label{fig:transition_a}
			}\hspace{0.5cm} 
			\subfigure[]{
				\includegraphics[width=0.4\textwidth]{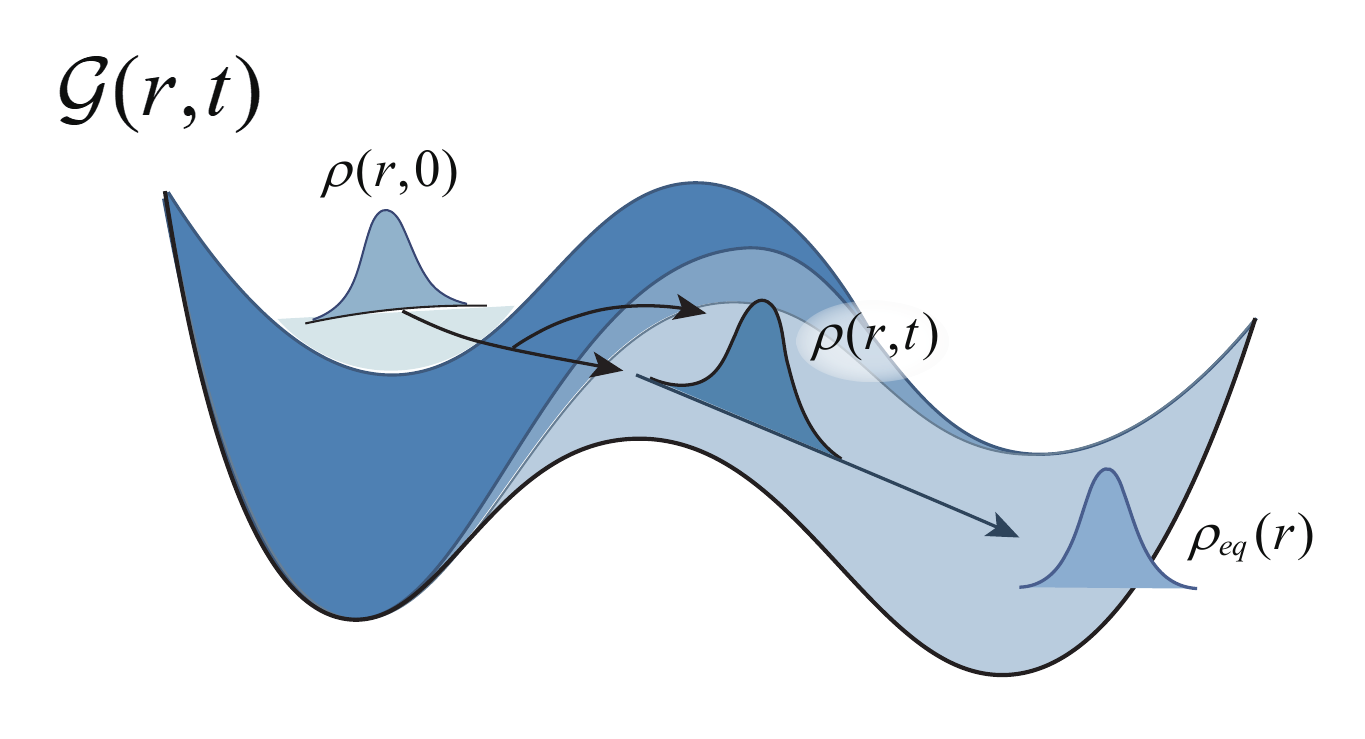}
				\label{fig:transition_b}
			}
			\caption{Schematic of the evolution from the metastable SBH state to the globally stable LBH state. (a) Spontaneous transition on a fixed free energy curve. (b) Controlled evolution under time-dependent external conditions.}
			\label{fig:transitions}
		\end{figure}

		Finite-time optimal control seeks to minimize dissipation over a prescribed duration $\tau$ by designing time-dependent external protocols under fixed bath temperature $T$ and mobility $\mu$ \cite{Schmiedl:2007,Aurell:2011ot}. Varying these external parameters introduces explicit time dependence into the generalized free energy, transforming the static potential into a dynamic landscape $\mathcal{G}(r,t)$. Consequently, while the spontaneous transition on the static landscape in Fig.~\ref{fig:transitions}(a) relies on sufficiently large thermal fluctuations to overcome the barrier, the dynamic driving in Fig.~\ref{fig:transitions}(b) continuously reshapes the potential to guide the radius distribution along a controlled pathway.
		The central objective is to identify the evolution connecting prescribed endpoint distributions $\rho(r,0)$ and $\rho(r,\tau)$ that minimizes the total dissipation $\Sigma(\tau)$ subject to the Fokker--Planck equation.
		
	For convenience in the following analysis, we introduce the characteristic quantity $\mathcal{V}(r,t)\equiv\mathcal{J}(r,t)/\rho(r,t)$ for $\rho>0$ \cite{Seifert:2012st,Aurell:2012ot}. Substituting this definition into Eq.~\eqref{eq:prob_current} gives
	\begin{equation}
		\mathcal{V}(r,t)=\mu\left[-\partial_r\mathcal{G}(r,t)
		-T\partial_r\ln\rho(r,t)\right].
		\label{eq:velocity}
	\end{equation}
	Integrating Eq.~\eqref{eq:epr_def} over the prescribed duration $\tau$ directly expresses the total entropy production in terms of this quantity \cite{Aurell:2012ot}
	\begin{equation}
		\Sigma(\tau)=\frac{1}{\mu T}
		\int_0^\tau\!\!\int_0^\infty
		\rho(r,t)\mathcal{V}(r,t)^2\,dr\,dt.
		\label{eq:Sigma_tau}
	\end{equation}
    Minimizing this integral subject to probability conservation gives the least entropy production compatible with the prescribed endpoints and duration.

\begin{figure}[!htbp]
			\centering
			\includegraphics[width=0.6\textwidth]{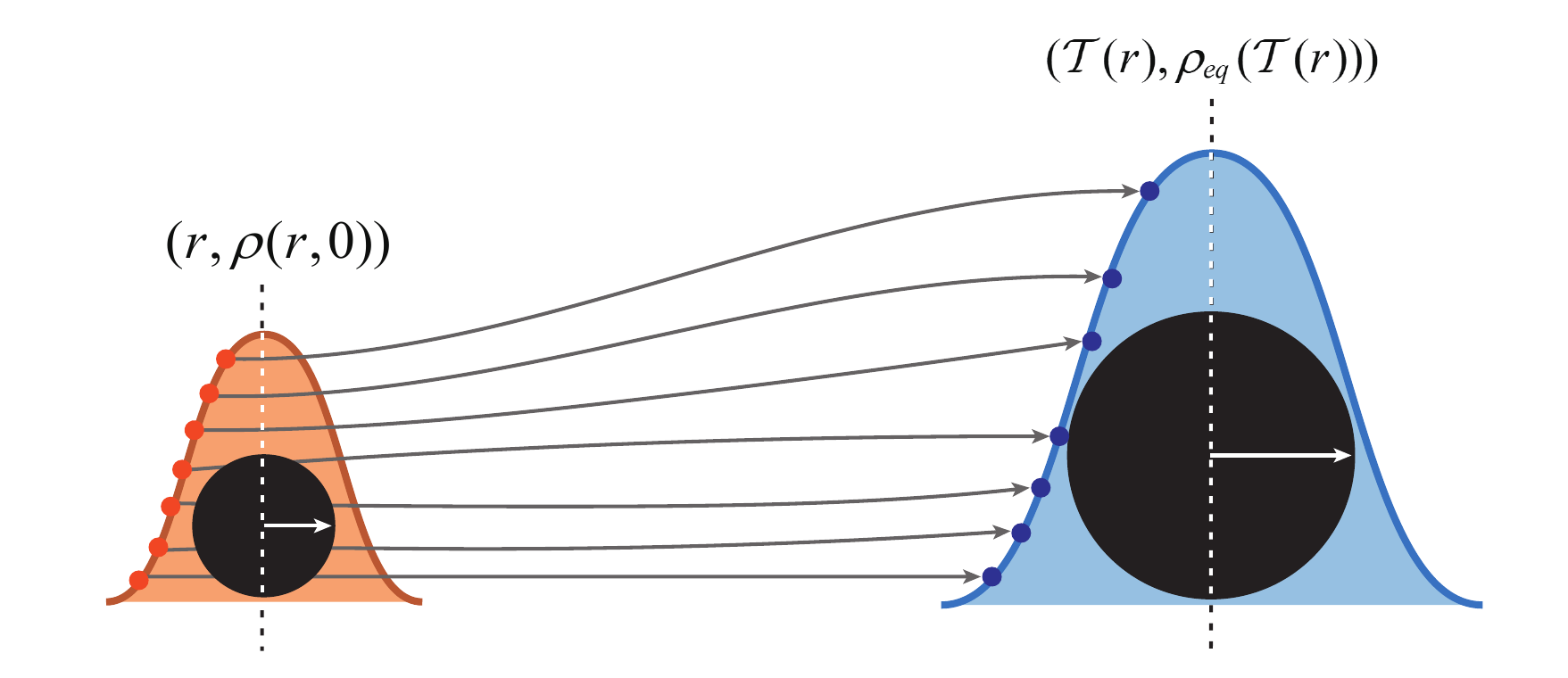}
			\caption{Schematic of the optimal transport map $r\mapsto\mathcal{T}(r)$. It minimizes the average squared displacement by pairing initial and target radii ($r$ and $\mathcal{T}(r)$) that share identical cumulative probabilities.}
			\label{fig:kantorovich}
		\end{figure}

		Finding this least dissipative transition is mathematically equivalent to optimal transport \cite{Aurell:2012ot}. In its static formulation, one seeks a spatial mapping $r \mapsto \mathcal{T}(r)$ that directly rearranges the initial distribution $\rho(r,0)$ into the target distribution $\rho_{\mathrm{eq}}(r)$, as illustrated in Fig.~\ref{fig:kantorovich}.
		For the positive endpoint densities considered here, the one-dimensional optimal map minimizes the average squared displacement by strictly preserving the spatial ordering of the radii ($r_1 < r_2 \implies \mathcal{T}(r_1) < \mathcal{T}(r_2)$). This strict ordering requires mapping each initial radius $r$ to a target radius $\mathcal{T}(r)$ such that the probability integrated up to $r$ in $\rho(r,0)$ exactly equals the probability integrated up to $\mathcal{T}(r)$ in $\rho_{\mathrm{eq}}(r)$. Under this static formulation, the minimum transport cost defines the squared $2$-Wasserstein distance, denoted by $\mathcal{W}_{2,\mathrm{stat}}^2$ \cite{Villani:2009}
		\begin{equation}
			\mathcal{W}_{2,\mathrm{stat}}^2(\rho(r,0),\rho_{\mathrm{eq}}(r))
			=\inf_{\mathcal{T}}\int_0^\infty
			[\mathcal{T}(r)-r]^2\rho(r,0)\,dr.
			\label{eq:static_transport_cost}
		\end{equation}
		Here $\inf_{\mathcal{T}}$ denotes the greatest lower bound of the cost over all maps that transform $\rho(r,0)$ into $\rho_{\mathrm{eq}}(r)$.

\begin{figure}[!tbp]
			\centering
			\includegraphics[width=0.6\textwidth]{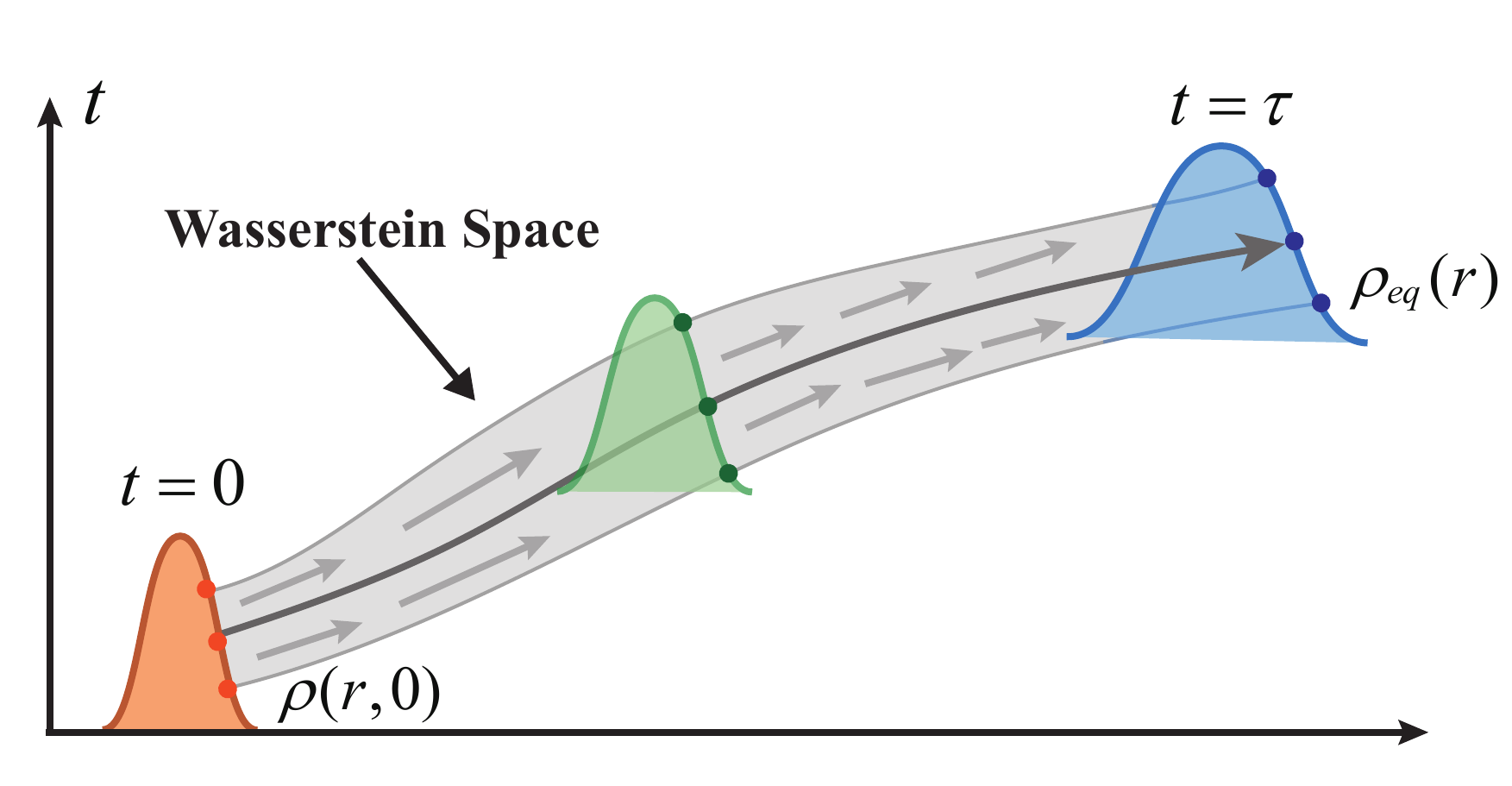}
			\caption{Schematic of continuous probability transport between the initial and target distributions in Wasserstein space.}
			\label{fig:benamou}
		\end{figure}

		While the static mapping determines the optimal spatial pairing and establishes the geometric distance $\mathcal{W}_{2,\mathrm{stat}}$, it does not prescribe how the probability distribution evolves continuously in time over the duration $\tau$. To address this, Benamou and Brenier introduced a dynamical formulation in terms of the evolving probability density $\rho(r,t)$ and the quantity $\mathcal{V}(r,t)$ \cite{Benamou:2000bb}
		\begin{equation}
			\mathcal{W}_{2,\mathrm{dyn}}^2(\rho(r,0),\rho_{\mathrm{eq}}(r))
			=\tau\inf_{\rho,\mathcal{V}}
			\int_0^\tau\!\!\int_0^\infty\rho(r,t)\mathcal{V}(r,t)^2\,dr\,dt,
			\label{eq:bb_tau}
		\end{equation}
		where the infimum is taken over all paths connecting $\rho(r,0)$ and $\rho_{\mathrm{eq}}(r)$ subject to the continuity equation with vanishing boundary current, as illustrated in Fig.~\ref{fig:benamou}. 
		This dynamical formulation yields the same squared distance as the static definition in Eq.~\eqref{eq:static_transport_cost}, namely $\mathcal{W}_{2,\mathrm{dyn}}^2=\mathcal{W}_{2,\mathrm{stat}}^2$ \cite{Benamou:2000bb,Villani:2009}.

		Comparing Eq.~\eqref{eq:Sigma_tau} with Eq.~\eqref{eq:bb_tau} shows that the dynamical formulation of the $2$-Wasserstein distance sets a lower bound on the finite-time entropy production \cite{Aurell:2011ot,Aurell:2012ot,Nakazato:2021}
		\begin{equation}
			\Sigma(\tau)\geq\Sigma_{\min}(\tau)
			\equiv\frac{\mathcal{W}_{2,\mathrm{dyn}}^2(\rho(r,0),\rho_{\mathrm{eq}}(r))}{\mu T\tau}.
			\label{eq:speed_limit}
		\end{equation}
        For fixed endpoint distributions, the minimum entropy production decreases as $1/\tau$ and tends to zero in the quasistatic limit. Conversely, for a given total entropy production $\Sigma(\tau)$, rearranging Eq.~\eqref{eq:speed_limit} sets a lower bound on the transition duration \cite{Aurell:2012ot,Nakazato:2021}
        \begin{equation}
        	\tau \geq \tau_{\min} \equiv \frac{\mathcal{W}_{2,\mathrm{dyn}}^2(\rho(r,0),\rho_{\mathrm{eq}}(r))}{\mu T \Sigma(\tau)}.
        \end{equation}
        The equality $\tau=\tau_{\min}$ is attained only by controlling the evolution so that the distribution $\rho(r,t)$ follows the optimal path connecting $\rho(r,0)$ and $\rho(r,\tau)$ with minimal dissipation.

		\subsection{Pressure and Electrostatic Potential Control}
		\label{sec:gaussian_control}
		
		To obtain explicit control protocols, the initial distribution $\rho(r,0)$ and the target equilibrium distribution $\rho(r,\tau)=\rho_{\mathrm{eq}}(r)$ are taken from the local Gaussian approximation in Eq.~\eqref{eq:endpoint_gaussians}. Evaluating the minimum finite-time entropy production between these Gaussian endpoints requires calculating their $2$-Wasserstein distance in its static formulation in Eq~\eqref{eq:static_transport_cost} via the optimal map $\mathcal{T}(r)$. Applying the cumulative probability matching condition from Section~\ref{sec:minimum_entropy} yields \cite{Villani:2009}
		\begin{equation}
			\int_0^r\rho(x,0)\,dx
			=\int_0^{\mathcal{T}(r)}\rho(y,\tau)\,dy.
			\label{eq:static_probability_matching}
		\end{equation}
		After substituting Eq.~\eqref{eq:endpoint_gaussians}, the integrals of these two distinct Gaussian distributions must be transformed into integrals over the standard normal distribution to solve for $\mathcal{T}(r)$. This is explicitly achieved by introducing the standardized variables $z=(x-r_{\mathrm{ms}})/\sigma_{\mathrm{ms}}$ on the left and $z=(y-r_{\mathrm{sl}})/\sigma_{\mathrm{sl}}$ on the right, which yields
		\begin{equation*}
			\int_{-\infty}^{(r-r_{\mathrm{ms}})/\sigma_{\mathrm{ms}}}
			\frac{e^{-z^2/2}}{\sqrt{2\pi}}\,dz
			=\int_{-\infty}^{[\mathcal{T}(r)-r_{\mathrm{sl}}]/\sigma_{\mathrm{sl}}}
			\frac{e^{-z^2/2}}{\sqrt{2\pi}}\,dz.
		\end{equation*}
		With identical positive integrands, this equality requires the upper limits to coincide
		\begin{equation*}
			\frac{\mathcal{T}(r)-r_{\mathrm{sl}}}{\sigma_{\mathrm{sl}}}
			=\frac{r-r_{\mathrm{ms}}}{\sigma_{\mathrm{ms}}}.
		\end{equation*}
		Solving this relation for the target radius yields
		\begin{equation}
			\mathcal{T}(r)=r_{\mathrm{sl}}+\frac{\sigma_{\mathrm{sl}}}{\sigma_{\mathrm{ms}}}(r-r_{\mathrm{ms}}).
			\label{eq:gaussian_optimal_map}
		\end{equation}
		Substituting $r=r_{\mathrm{ms}}+(r-r_{\mathrm{ms}})$ into the displacement $\mathcal{T}(r)-r$ decomposes it into two distinct parts
		\begin{equation}
			\mathcal{T}(r)-r
			=(r_{\mathrm{sl}}-r_{\mathrm{ms}})+\frac{\sigma_{\mathrm{sl}}-\sigma_{\mathrm{ms}}}{\sigma_{\mathrm{ms}}}(r-r_{\mathrm{ms}}).
			\label{eq:displacement_decomposition}
		\end{equation}
		The first term represents the shift between the mean SBH and LBH radii, whereas the second term accounts for the change in fluctuation width from $\sigma_{\mathrm{ms}}$ to $\sigma_{\mathrm{sl}}$. Substituting the displacement Eq.~\eqref{eq:displacement_decomposition} into Eq.~\eqref{eq:static_transport_cost} yields
		\begin{equation}
			\begin{aligned}
				\mathcal{W}_{2,\mathrm{stat}}^2(\rho(r,0),\rho(r,\tau))
				&\simeq\int_0^\infty\rho(r,0)
				\left[(r_{\mathrm{sl}}-r_{\mathrm{ms}})+\frac{\sigma_{\mathrm{sl}}-\sigma_{\mathrm{ms}}}{\sigma_{\mathrm{ms}}}(r-r_{\mathrm{ms}})\right]^2dr\\
				&\simeq(r_{\mathrm{sl}}-r_{\mathrm{ms}})^2+(\sigma_{\mathrm{sl}}-\sigma_{\mathrm{ms}})^2.
			\end{aligned}
			\label{eq:gaussian_w2}
		\end{equation}
		The minimum cost therefore depends on the differences in mean radii and widths between the initial and final distributions.  Since $\mathcal{W}_{2,\mathrm{dyn}}^2=\mathcal{W}_{2,\mathrm{stat}}^2$, the static result in Eq.~\eqref{eq:gaussian_w2} can be used directly in the entropy production bound in Eq.~\eqref{eq:speed_limit}. This fixes the minimum entropy production for a prescribed duration $\tau$, but does not specify the intermediate path.
		
		To determine this path, we turn to the dynamical formulation in Eq.~\eqref{eq:bb_tau}, where attaining $\mathcal{W}_{2,\mathrm{dyn}}^2$ requires minimizing the integral of $\rho\mathcal{V}^2$ over all evolutions connecting the fixed endpoints. This minimization is a variational problem for $\rho(r,t)$ and $\mathcal{V}(r,t)$, which are constrained by the continuity equation. Enforcing this constraint via a Lagrange multiplier $\lambda(r,t)$ yields an integral whose first variation with respect to $\rho$ and $\mathcal{V}$ vanishes at the minimum \cite{Benamou:2000bb,Aurell:2012ot}
		\begin{equation}
			\delta\!\int_0^\tau\!\!\int_0^\infty
			\left\{\rho \mathcal{V}^2+\lambda\left[\partial_t\rho+
			\partial_r(\rho \mathcal{V})\right]\right\}\,dr\,dt=0.
			\label{eq:transport_variation}
		\end{equation}
		Throughout this derivation, $\rho$, $\mathcal{V}$, and $\lambda$ depend on $r$ and $t$, with $(r,t)$ omitted to simplify the notation.
		After applying integration by parts and discarding the vanishing boundary terms, the stationarity condition requires the coefficients of $\delta \mathcal{V}$ and $\delta \rho$ to vanish independently, which, for $\rho > 0$, yields
		\begin{equation*}
			2\mathcal{V}=\partial_r\lambda,
			\qquad \mathcal{V}^2-\partial_t\lambda-\mathcal{V}\partial_r\lambda=0.
		\end{equation*}
		Substituting the first relation into the second yields
		\begin{equation*}
			\partial_t\lambda=-\mathcal{V}^2.
		\end{equation*}
		Differentiating the first relation with respect to $t$ and the above equation with respect to $r$ gives
		\begin{equation*}
			\partial_t(2\mathcal{V})=\partial_t(\partial_r\lambda)=\partial_r(\partial_t\lambda)=-2\mathcal{V}\partial_r\mathcal{V},
		\end{equation*}
		where the order of partial differentiation is interchanged, and
		$\partial_t\lambda=-\mathcal{V}^2$ is used to eliminate $\lambda$. This simplifies to the evolution equation for $\mathcal{V}$
		\begin{equation}
			\partial_t\mathcal{V}+\mathcal{V}\partial_r\mathcal{V}=0.
			\label{eq:velocity_evolution}
		\end{equation}
		To solve Eq.~\eqref{eq:velocity_evolution} by following the transport of probability, recall that the static map in Eq.~\eqref{eq:static_probability_matching} pairs initial and final radii with equal cumulative probabilities. At intermediate times, we define a moving radius $r(t)$ such that the cumulative probability below $r(t)$ remains equal to that below $r(0)$ initially, so that $r(t)$ moves continuously from $r(0)$ to $r(\tau)=\mathcal{T}(r(0))$. Differentiating this constant cumulative probability with respect to time gives
		\begin{equation*}
			\begin{aligned}
				0&=\frac{d}{dt}\int_0^{r(t)}\rho(x,t)\,dx
				=\rho(r(t),t)\frac{dr(t)}{dt}
				+\int_0^{r(t)}\partial_t\rho(x,t)\,dx\\
				&=\rho(r(t),t)\frac{dr(t)}{dt}
				-\mathcal{J}(r(t),t)+\mathcal{J}(0,t),
			\end{aligned}
		\end{equation*}
		where the second line uses the continuity equation in Eq.~\eqref{eq:continuity}. The boundary condition $\mathcal{J}(0,t)=0$ eliminates the final term; where $\rho(r(t),t)>0$, dividing by $\rho(r(t),t)$ and applying the definition $\mathcal{V}=\mathcal{J}/\rho$ yield
		\begin{equation*}
			\frac{dr(t)}{dt}
			=\frac{\mathcal{J}(r(t),t)}{\rho(r(t),t)}
			=\mathcal{V}(r(t),t).
		\end{equation*}
		This relation clarifies the physical meaning of the local mean velocity $\mathcal{V}$, which describes the motion of a radius enclosing a fixed cumulative probability \cite{Aurell:2012ot}. Taking the time derivative of the velocity along $r(t)$ and substituting Eq.~\eqref{eq:velocity_evolution} then yields \cite{Benamou:2000bb}
		\begin{equation*}
			\frac{d}{dt}\mathcal{V}(r(t),t)
			=\partial_t\mathcal{V}+\frac{dr(t)}{dt}\partial_r\mathcal{V}
			=\partial_t\mathcal{V}+\mathcal{V}\partial_r\mathcal{V}=0.
		\end{equation*}
		The velocity therefore remains constant along $r(t)$. Moving from $r(0)$ to $r(\tau)=\mathcal{T}(r(0))$ at this constant velocity over the duration $\tau$ and applying Eq.~\eqref{eq:displacement_decomposition} gives
		\begin{equation*}
			\mathcal{V}(r(0),0)=\frac{\mathcal{T}(r(0))-r(0)}{\tau}
			=\frac{r_{\mathrm{sl}}-r_{\mathrm{ms}}}{\tau}
			+\frac{\sigma_{\mathrm{sl}}-\sigma_{\mathrm{ms}}}{\tau\sigma_\mathrm{ms}}[r(0)-r_{\mathrm{ms}}].
		\end{equation*}
        Here, $r(0)$ denotes an arbitrary radius in the initial distribution, whereas $r_{\mathrm{ms}}$ is its mean. Integrating $dr/dt=\mathcal{V}$ with the initial velocity $\mathcal{V}(r(0),0)$ obtained above gives
        \begin{equation*}
            \begin{aligned}
                r(t)&=r(0)+t\,\mathcal{V}(r(0),0)\\
                &=r(0)+\frac{t}{\tau}(r_{\mathrm{sl}}-r_{\mathrm{ms}})
                +\frac{t}{\tau}\frac{\sigma_{\mathrm{sl}}-\sigma_{\mathrm{ms}}}{\sigma_{\mathrm{ms}}}[r(0)-r_{\mathrm{ms}}].
            \end{aligned}
        \end{equation*}
        Writing $r(0)=r_{\mathrm{ms}}+[r(0)-r_{\mathrm{ms}}]$ and collecting the terms proportional to $r(0)-r_{\mathrm{ms}}$ then yields
        \begin{equation}
            r(t)=r_{\mathrm{ms}}+\frac{t}{\tau}(r_{\mathrm{sl}}-r_{\mathrm{ms}})
            +\left[1+\frac{t}{\tau}\frac{\sigma_{\mathrm{sl}}-\sigma_{\mathrm{ms}}}{\sigma_{\mathrm{ms}}}\right]
            [r(0)-r_{\mathrm{ms}}].\label{eq:optimal_trajectory}
        \end{equation}
		This linear relation shifts the center of the initial distribution and uniformly scales its width. Such transformations preserve the Gaussian profile \cite{Takatsu:2011gaussian}. Consequently, the instantaneous probability density is fully specified by its evolving mean $r_c(t)$ and variance $\sigma(t)^2$.

		To explicitly determine this evolving mean, the trajectory $r(t)$ is averaged over the initial distribution $\rho(r,0)$. Centered at $r_{\mathrm{ms}}$, the initial state ensures that the expectation value of its spatial deviation vanishes ($\langle r(0)-r_{\mathrm{ms}} \rangle_0 = 0$). This averaging eliminates the final term in the trajectory equation, directly yielding the mean radius
		\begin{equation}
			r_c(t)=r_{\mathrm{ms}}+\frac{t}{\tau}(r_{\mathrm{sl}}-r_{\mathrm{ms}}).
			\label{eq:optimal_mean}
		\end{equation}
		Subtracting the mean $r_c(t)$ from the trajectory in Eq.~\eqref{eq:optimal_trajectory} isolates the spatial deviation
		\begin{equation}
			r(t)-r_c(t)=\left[1+\frac{t}{\tau}\frac{\sigma_{\mathrm{sl}}-\sigma_{\mathrm{ms}}}{\sigma_{\mathrm{ms}}}\right][r(0)-r_{\mathrm{ms}}].
			\label{eq:radius_offset}
		\end{equation}
		Averaging this squared deviation over the initial distribution $\rho(r,0)$ explicitly determines the evolving variance $\sigma(t)^2$. Using the initial variance $\sigma_{\mathrm{ms}}^2$ gives
		\begin{equation*}
			\sigma(t)^2=\left[1+\frac{t}{\tau}\frac{\sigma_{\mathrm{sl}}-\sigma_{\mathrm{ms}}}{\sigma_{\mathrm{ms}}}\right]^2\sigma_{\mathrm{ms}}^2.
		\end{equation*}
		This quadratic form ensures that the standard deviation undergoes a linear evolution, connecting the initial and target distribution widths
		\begin{equation}
			\sigma(t)=\sigma_{\mathrm{ms}}+\frac{t}{\tau}(\sigma_{\mathrm{sl}}-\sigma_{\mathrm{ms}}).
			\label{eq:optimal_width}
		\end{equation}
	    Combining Eqs.~\eqref{eq:radius_offset} and \eqref{eq:optimal_width} gives
		\begin{equation*}
			\frac{r(t)-r_c(t)}{\sigma(t)}=\frac{r(0)-r_{\mathrm{ms}}}{\sigma_{\mathrm{ms}}}.
		\end{equation*}
		Since the right-hand side is constant along each trajectory, differentiating with respect to time and using $dr/dt=\mathcal{V}$ yields the local mean velocity
		\begin{equation}
			\mathcal{V}(r,t)=\dot r_c(t)+
			\frac{\dot\sigma(t)}{\sigma(t)}[r-r_c(t)].
			\label{eq:gaussian_velocity}
		\end{equation}
		Along the optimal evolution, the density $\rho(r,t)$ takes the Gaussian form determined by the mean radius and variance obtained above \cite{Aurell:2012ot,Nakazato:2021}
		\begin{equation}
			\rho(r,t)\simeq\frac{1}{\sqrt{2\pi}\sigma(t)}
			\exp\!\left[-\frac{(r-r_c(t))^2}{2\sigma(t)^2}\right].
			\label{eq:gaussian_density}
		\end{equation}
		With the probability density $\rho(r,t)$ and optimal mean velocity $\mathcal{V}(r,t)$ above, the entropy production evaluated from Eq.~\eqref{eq:Sigma_tau} matches the minimum dissipation determined by  Eq.~\eqref{eq:gaussian_w2}. This confirms that the derived evolution attains the lower bound on dissipation within the Gaussian approximation.

\begin{figure}[!htbp]
			\centering
			\begin{minipage}{0.48\textwidth}
				\centering
				\includegraphics[width=\linewidth]{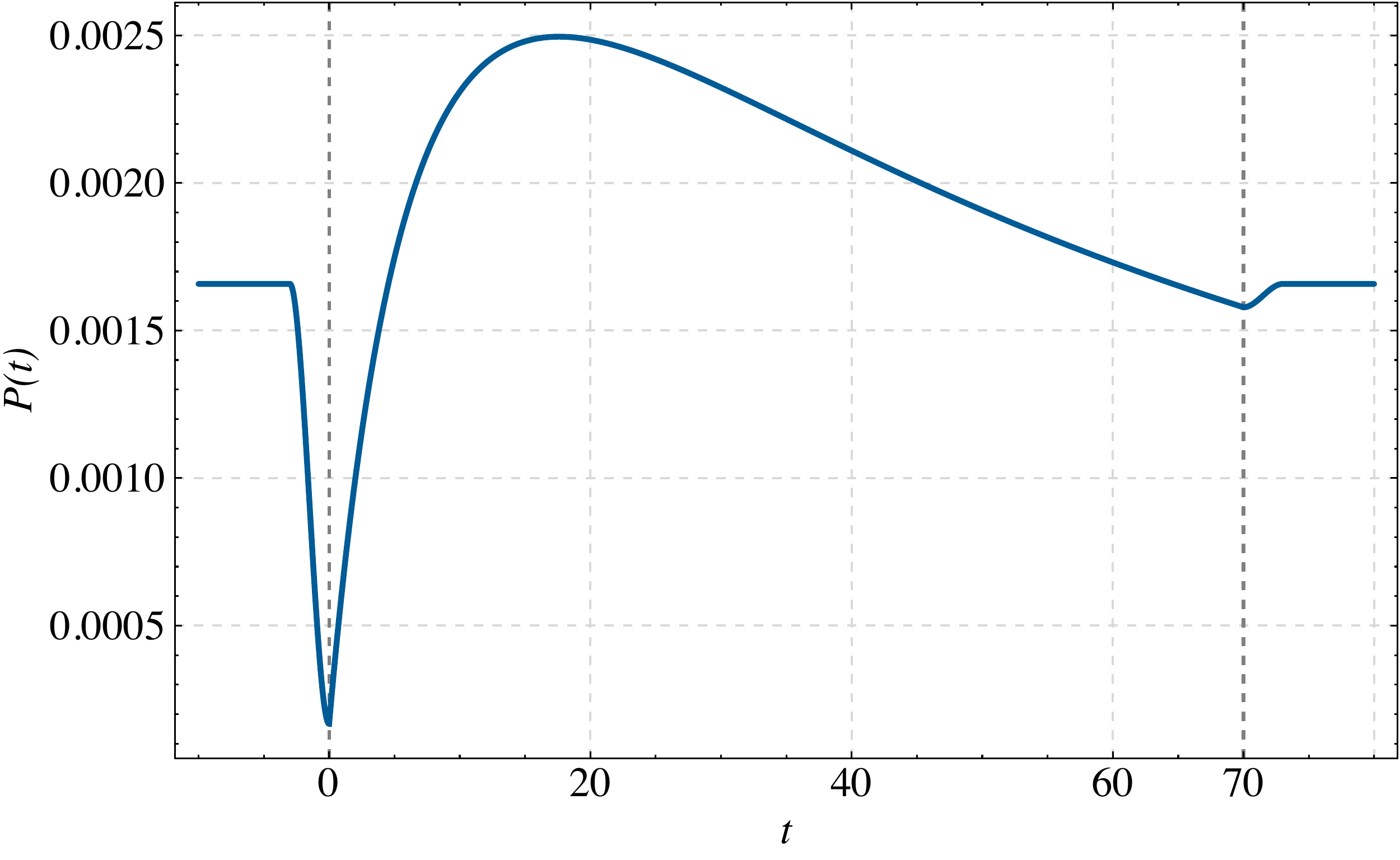}
			\end{minipage}\hfill
			\begin{minipage}{0.48\textwidth}
				\centering
				\includegraphics[width=\linewidth]{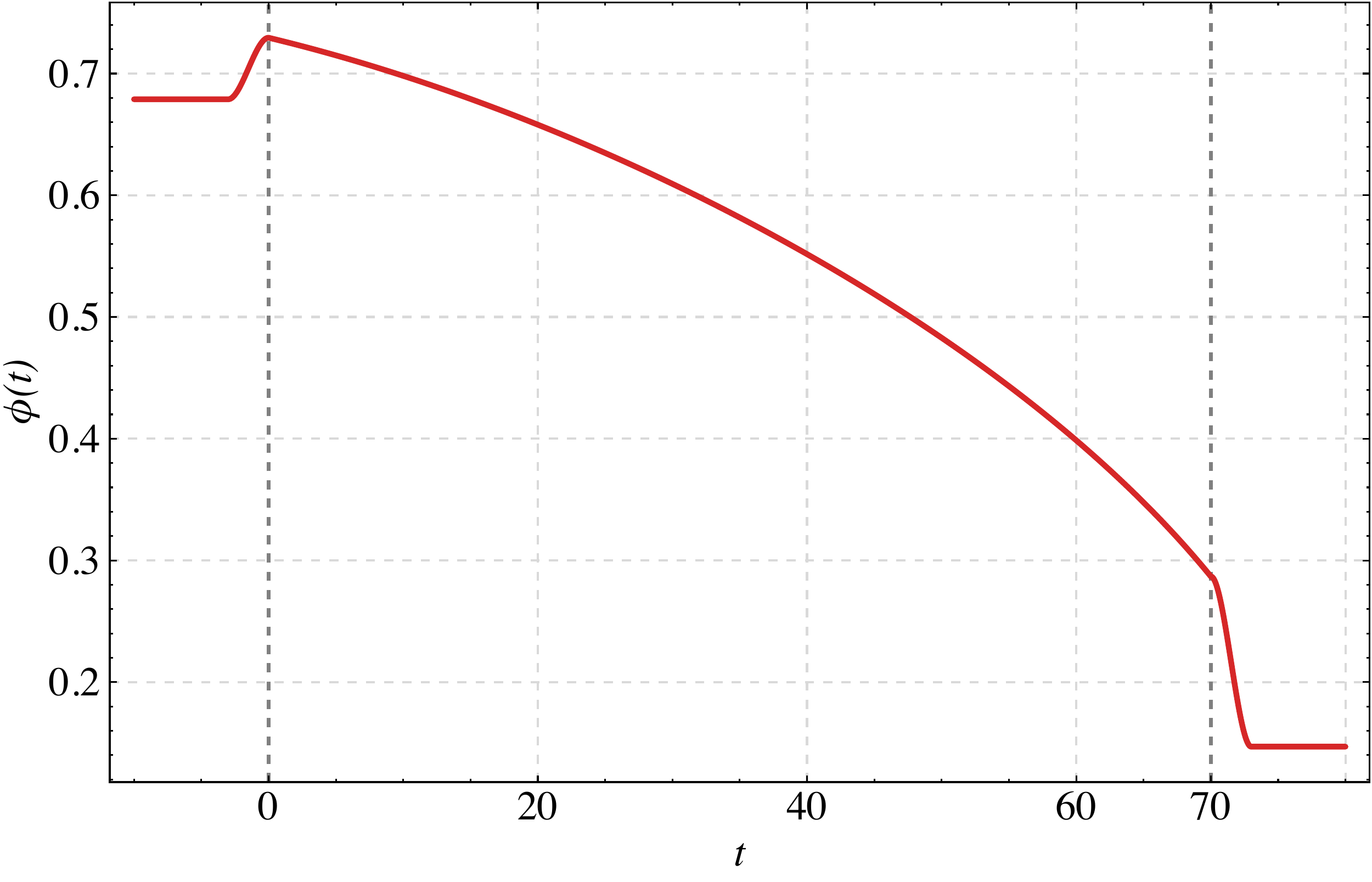}
			\end{minipage}
			\caption{Pressure $P(t)$ and electrostatic potential $\Phi(t)=Q(t)/r_c(t)$ for a transition of duration $\tau=70$. The potential is evaluated at the mean horizon radius.}
			\label{fig:control_protocols}
		\end{figure}

		To realize this optimal evolution, the conditions on the dynamic generalized free energy $\mathcal{G}(r,t)$ are determined from the physical velocity field in Eq.~\eqref{eq:velocity}
		\begin{equation*}
			-T\partial_r\ln\rho(r,t) = \frac{T}{\sigma(t)^2}[r-r_c(t)].
		\end{equation*}
		Concurrently, applying the local quadratic approximation from Eq.~\eqref{eq:gaussian_free_energy} around the evolving mean $r_c(t)$ linearizes the free energy gradient. Inserting these evaluated components back into Eq.~\eqref{eq:velocity} directly yields
		\begin{equation}
			\mathcal{V}(r,t)\simeq-\mu\mathcal{G}'(r_c(t),t)
			+\mu\left[\frac{T}{\sigma(t)^2}-\mathcal{G}''(r_c(t),t)\right][r-r_c(t)].
			\label{eq:local_flow_matching}
		\end{equation}
		Equating the physical velocity field in Eq.~\eqref{eq:local_flow_matching} to the optimal velocity field in Eq.~\eqref{eq:gaussian_velocity} yields
		\begin{align}
			\mathcal{G}'(r_c,t)&=-\frac{\dot r_c}{\mu},
			\label{eq:constraint1}\\
			\mathcal{G}''(r_c,t)&=\frac{T}{\sigma(t)^2}
			-\frac{\dot\sigma}{\mu\sigma(t)}.
			\label{eq:constraint2}
		\end{align}
		In extended black hole thermodynamics, the two conditions in Eqs.~\eqref{eq:constraint1} and \eqref{eq:constraint2} are realized by varying the pressure $P(t)$ associated with dynamical vacuum energy \cite{Teitelboim:1985lambda} and the charge $Q(t)$ \cite{Chamblin:1999charged}. Evaluating the radial derivatives of the generalized free energy in Eq.~\eqref{eq:free_energy} at the mean horizon radius gives
		\begin{align}
			\mathcal{G}'(r_c,t)
			&=\frac{1}{2}+4\pi P(t)r_c^2-\frac{Q(t)^2}{2r_c^2}-2\pi Tr_c,
			\label{eq:rnads_first_derivative}\\
			\mathcal{G}''(r_c,t)
			&=8\pi P(t)r_c+\frac{Q(t)^2}{r_c^3}-2\pi T.
			\label{eq:rnads_second_derivative}
		\end{align}
		Here, adjusting the black hole charge requires varying an external control parameter, namely the electrostatic potential supplied by the external source. Treating $Q(t)$ as a deterministic time-dependent parameter assumes that the response time of this source lies between the timescale of local radius fluctuations and that of the controlled evolution, with charge fluctuations neglected as a separate approximation. Expressed in terms of the electrostatic potential $\Phi(t)$ evaluated at the mean radius, the charge satisfies
		\begin{equation*}
			Q(t) = r_c(t)\Phi(t).
		\end{equation*}
		Substituting this relation into Eqs.~\eqref{eq:rnads_first_derivative} and \eqref{eq:rnads_second_derivative} and imposing the matching conditions in Eqs.~\eqref{eq:constraint1} and \eqref{eq:constraint2} yields the optimal protocols for the pressure and electrostatic potential
		\begin{align}
			&P(t)=\frac{1}{16\pi r_c(t)}
			\left[\frac{T}{\sigma(t)^2}-\frac{\dot\sigma(t)}{\mu\sigma(t)}+6\pi T
			-\frac{1+2\dot r_c(t)/\mu}{r_c(t)}\right],
			\label{eq:optimal_P}\\
			&\Phi(t)^2=\frac{1}{2}
			\left\{1+\frac{2\dot r_c(t)}{\mu}
			+r_c(t)\left[\frac{T}{\sigma(t)^2}-\frac{\dot\sigma(t)}{\mu\sigma(t)}-2\pi T\right]\right\}.
			\label{eq:optimal_Phi}
		\end{align}
	The protocols are evaluated for a duration $\tau=70$, with the endpoint distributions prepared near the metastable SBH and stable LBH minima of the same reference free energy at fixed pressure and charge. The optimal transport trajectory maintains a nonzero velocity at both endpoints, theoretically demanding discontinuous jumps in the control parameters $P(t)$ and $\Phi(t)$ exactly at the temporal boundaries $t=0$ and $t=\tau$. To eliminate these endpoint discontinuities, the active driving protocols are continuously and rapidly interpolated back to their static baseline values immediately outside the optimal transport interval $0\leq t\leq \tau$, as explicitly depicted in Fig.~\ref{fig:control_protocols}. These brief joining intervals are excluded from the entropy production evaluated over $0\leq t\leq\tau$.

\begin{figure}[!htbp]
			\centering
			\includegraphics[width=0.48\linewidth]{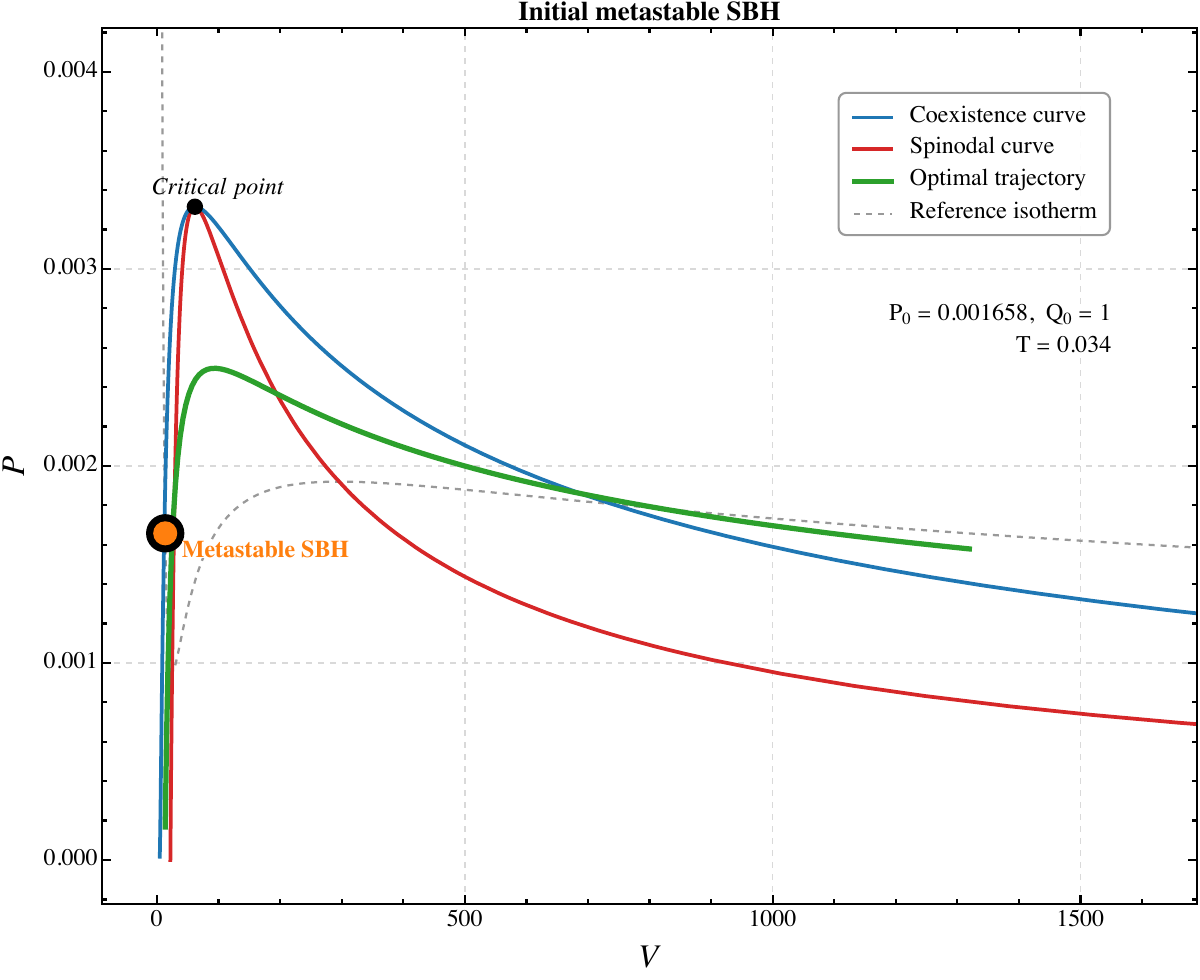}\hfill
			\includegraphics[width=0.48\linewidth]{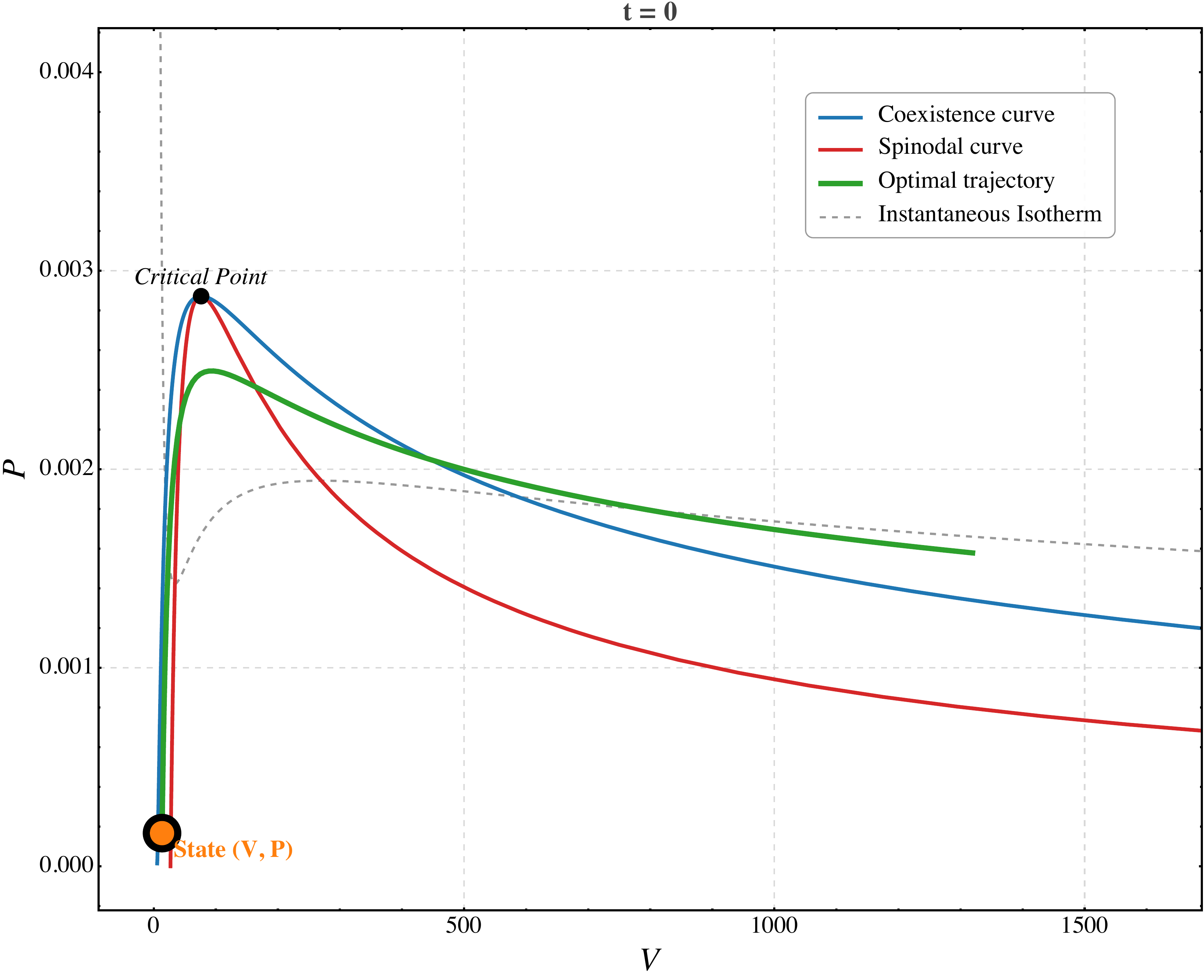}\\[1.5ex]
			\includegraphics[width=0.48\linewidth]{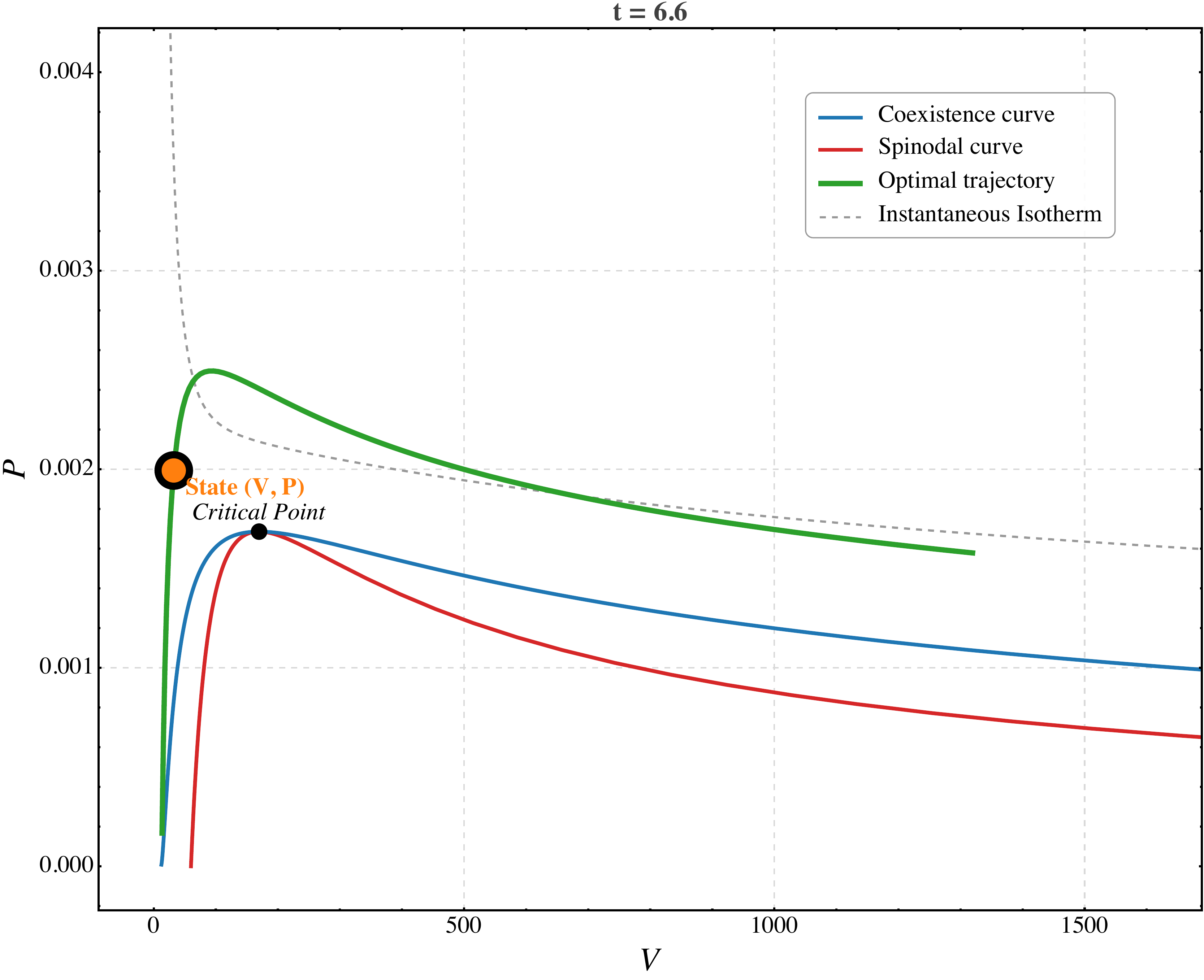}\hfill
			\includegraphics[width=0.48\linewidth]{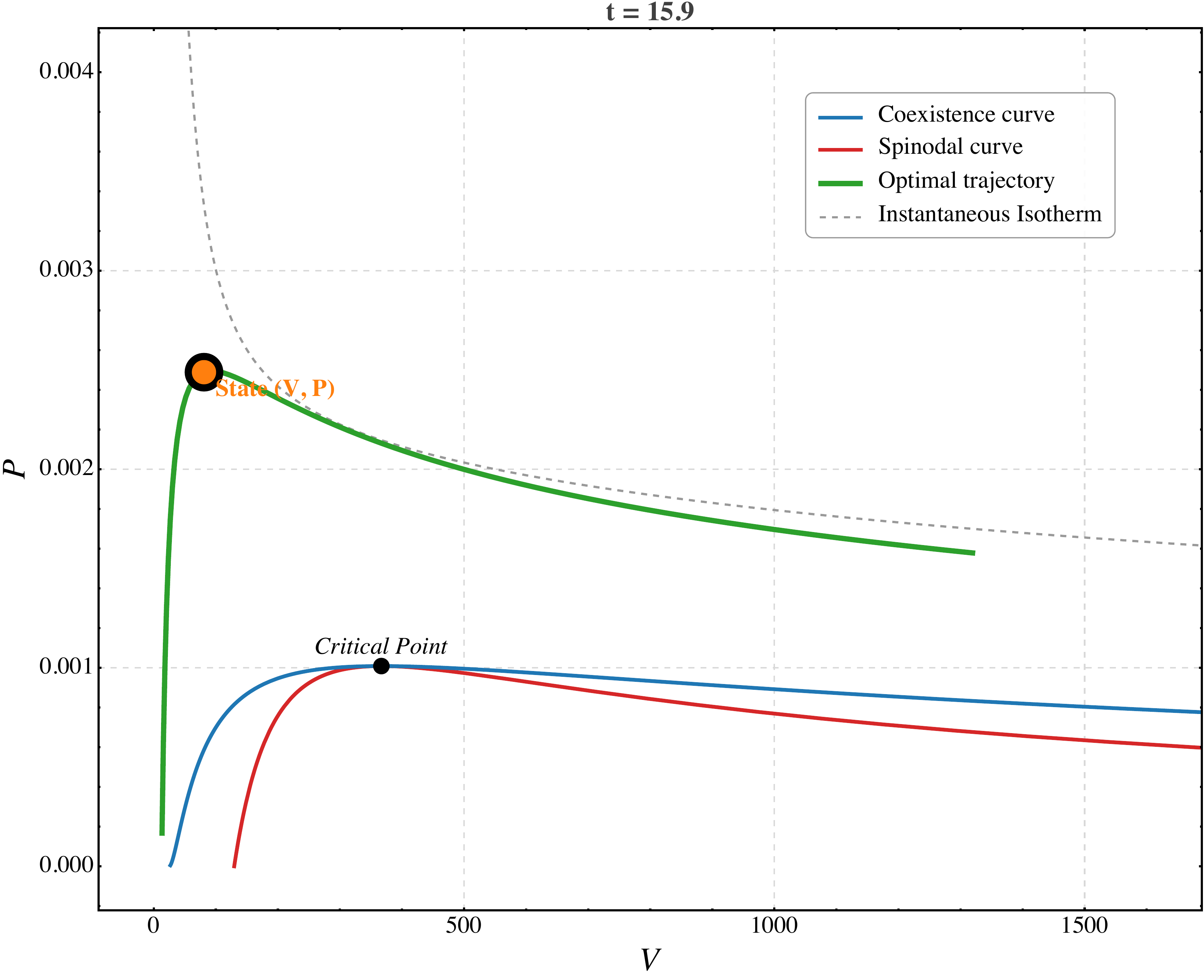}\\[1.5ex]
			\includegraphics[width=0.48\linewidth]{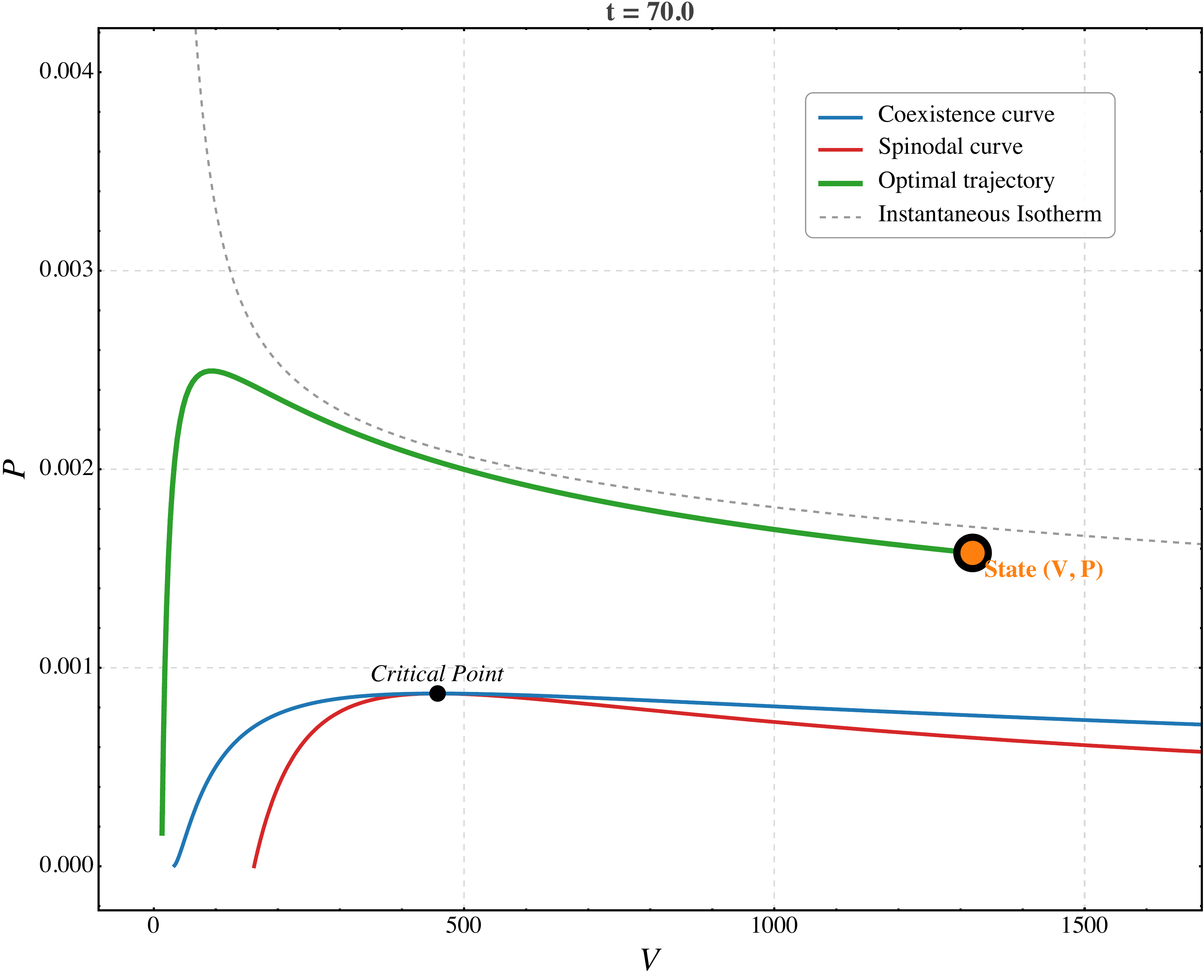}\hfill
			\includegraphics[width=0.48\linewidth]{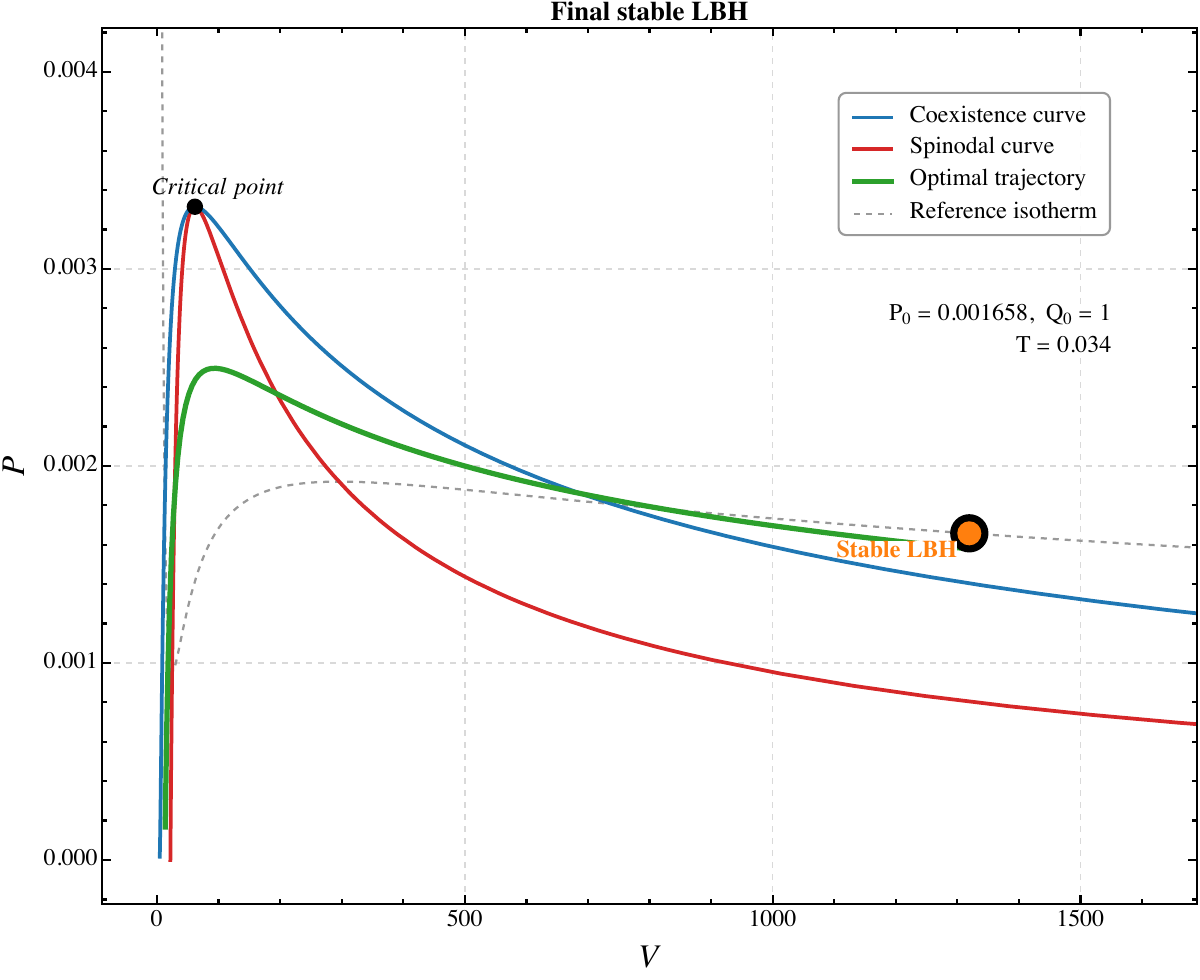}
			\caption{Controlled phase transition in the $P$--$V$ plane for $\tau=70$. The first and last panels show the initial metastable SBH and final stable LBH at the same thermodynamic parameters, whereas the four intermediate panels show snapshots during control. The coexistence and spinodal curves are evaluated at $Q_0$ in the first and last panels and at $Q(t)$ during control.}\label{fig:pv_evolution}
		\end{figure}

		This controlled evolution maps out a continuous thermodynamic trajectory in the $P$--$V$ plane, as illustrated in Fig.~\ref{fig:pv_evolution}. 
		In this phase space, the blue and red curves represent the coexistence curve and the spinodal curve, respectively, which merge at the black critical point. The green curve shows the controlled evolution of the mean horizon radius and pressure in all six panels. The orange dot marks the state corresponding to each panel. In the first and last panels, the initial metastable SBH and the final stable LBH share the fixed pressure, charge, and bath temperature of the generalized free energy landscape in Fig.~\ref{fig:landscape}. During control, the coexistence and spinodal curves, together with the critical point, are evaluated at the prescribed charge $Q(t)=r_c(t)\Phi(t)$. The system is guided through the supercritical region, where the distinction between the small and large black hole phases vanishes, enabling a smooth, barrier-free transition.

		This supercritical route mirrors the classical continuity between liquid and gas, where varying temperature and pressure around the critical point connects the two phases without coexistence \cite{Ghoderao:2026co2}. Here, however, the bath temperature remains fixed while the pressure and electrostatic potential reshape the free energy landscape. Multiple paths bypass the barrier, each yielding a different total entropy production. For prescribed endpoint distributions and duration, minimizing this dissipation determines the specific control protocols in Eqs.~\eqref{eq:optimal_P} and \eqref{eq:optimal_Phi}.

		While optimal transport permits arbitrarily fast transitions at the cost of diverging dissipation, the constructed protocol must still describe a physical AdS black hole. Accordingly, both the Hawking temperature at the mean radius and the pressure must remain positive. Using $\mathcal{G}'=2\pi r_c(T_H-T)$, the drift matching condition in Eq.~\eqref{eq:constraint1} yields the instantaneous horizon temperature
		\begin{equation}
			T_H(r_c)=T-\frac{\dot r_c}{2\pi\mu r_c}.
			\label{eq:controlled_hawking_temperature}
		\end{equation}
		As the mean horizon radius increases ($\dot r_c>0$), the horizon temperature drops below the bath temperature. Since $r_c(t)$ increases from $r_{\mathrm{ms}}$, the condition $T_H(r_c)>0$ is most restrictive at the initial radius and gives
		\begin{equation}
			\tau > \frac{r_{\mathrm{sl}} - r_{\mathrm{ms}}}{2\pi \mu T r_{\mathrm{ms}}}.
			\label{eq:minimum_duration}
		\end{equation}
		This condition excludes the limit $\tau\to0$ for the constructed protocol.
		
\begin{figure}[!htbp]
			\centering
			\includegraphics[width=0.6\textwidth]{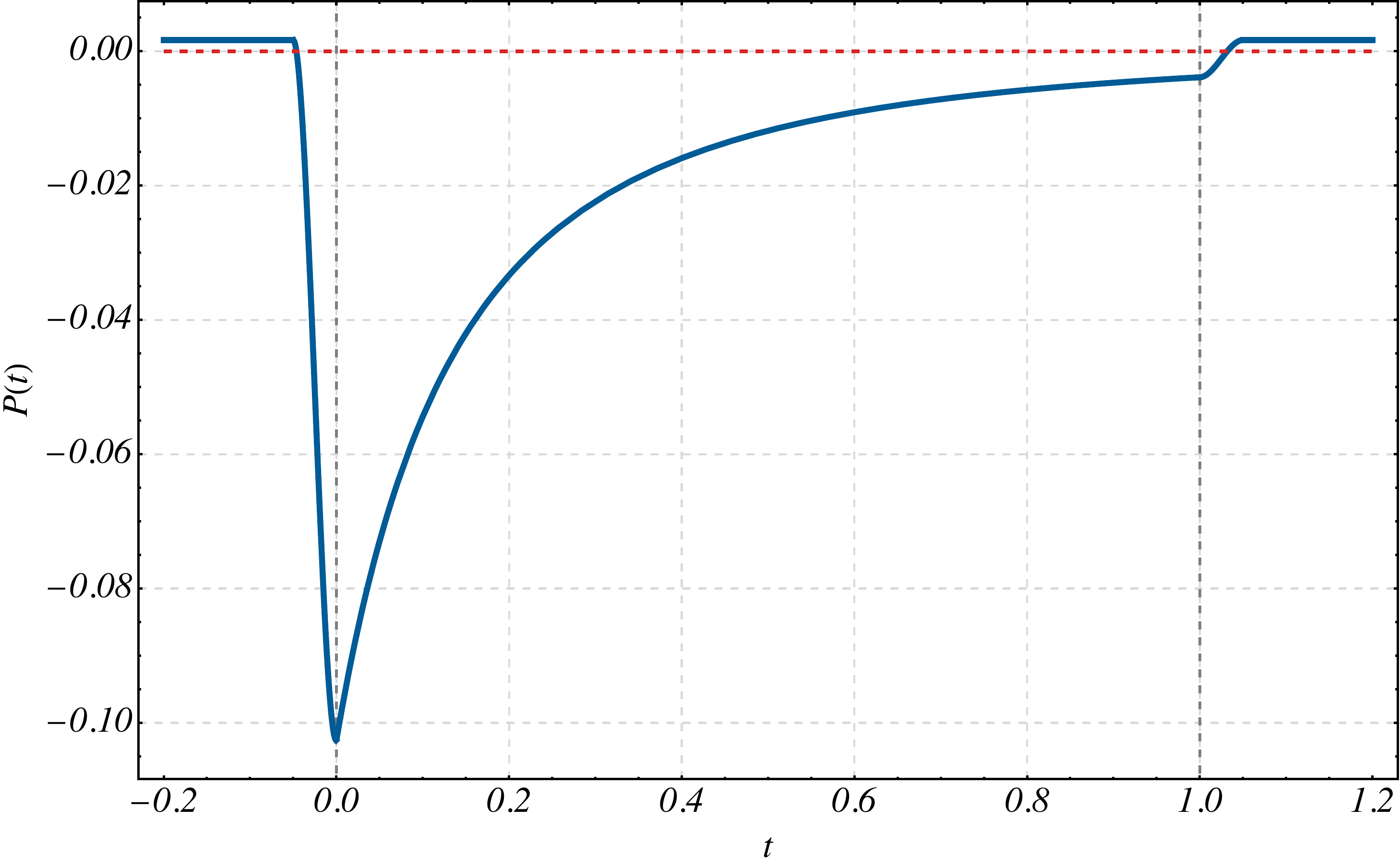}
			\caption{Negative pressure induced by excessively fast driving, illustrated for $\tau=1$. Violating the $P>0$ constraint changes the AdS background into a de Sitter spacetime, departing from the assumed AdS framework.}
			\label{fig:ads_ds}
		\end{figure}

		Furthermore, the extended thermodynamic phase space requires a positive pressure ($P>0$) to preserve the AdS background. As illustrated in Fig.~\ref{fig:ads_ds} for $\tau=1$, 
		shortening the duration increases the magnitudes of the negative terms $-2\dot r_c/(\mu r_c)$ and $-\dot\sigma/(\mu\sigma)$ in Eq.~\eqref{eq:optimal_P}, driving $P(t)$ below zero and shifting the asymptotic geometry toward a de Sitter spacetime. The requirement $P(t)>0$ therefore imposes an additional lower bound on the duration of this protocol, independently of an entropy production limit.

		\section{Conclusion}\label{V}
		
		This study establishes the minimum entropy production for the finite-time RN--AdS black hole phase transition. During a spontaneous transition at fixed thermodynamic parameters, the total dissipation is fixed by the initial and final states. However, driving the horizon radius distribution along the optimal transport path via time-dependent external controls reduces this irreversible loss to its theoretical minimum. Substituting this optimal evolution into the underlying stochastic dynamics yields the required control protocols.

		Applying these time-dependent controls to the pressure and electrostatic potential dynamically reshapes the free energy landscape, guiding the transition along a smooth, barrier-free path through the supercritical region, where crossover curves in the equilibrium phase diagram provide criteria for distinguishing between small and large-like black hole behavior~\cite{Li:2025csd,Xu:2026widom,DasBairagya:2020widom,Zhao:2025widom,Wang:2026supercritical}. This minimum entropy production is inversely proportional to the transition duration, with the prefactor determined by the geometric distance between the initial and final states. Consequently, driving the phase transition faster raises the lower bound on entropy production, establishing a physical tradeoff between transition speed and thermodynamic dissipation.
		
		However, even if arbitrarily large dissipation is allowed, the transition speed is still bounded by the physical requirements of the RN--AdS spacetime. Maintaining a physically valid dynamic horizon requires a positive Hawking temperature, which imposes an explicit minimum duration in Eq.~\eqref{eq:minimum_duration}. Furthermore, an excessively rapid transition requires a negative pressure, violating the AdS background condition. Together, these physical limits preclude an instantaneous phase transition. Beyond the local Gaussian approximation used to establish these limits, numerical solutions of the Fokker--Planck equation with the full generalized free energy will determine how closely physical transitions approach the theoretical bounds, while incorporating multiplicative noise will extend this optimal control framework to extreme driving regimes.

		\section*{Acknowledgment}
	    This work is supported by the National Natural Science Foundation of China (Grant Nos.12405071, 12275216, 12247103).

	\end{spacing}

	\providecommand{\href}[2]{#2}\begingroup
	\let\biblink\href
	\renewcommand{\href}[2]{\biblink{#1}{\textcolor{rossoCP3}{#2}}}
	\setstretch{1}
	\fontsize{11}{14}\selectfont
	\providecommand{\eprint}[2][]{\href{http://arxiv.org/abs/#2}{arXiv:#2}}
	\providecommand{\doi}[2]{\href{http://dx.doi.org/#2}{#1}}

	\endgroup

\end{document}